%% file: DJSCC-DiVeQ_arXiv.tex
\documentclass[journal]{IEEEtran}
\IEEEoverridecommandlockouts

\usepackage{newtxtext}
\usepackage{amsmath,amssymb}
\usepackage{graphicx}
\usepackage{booktabs}
\usepackage{cite}
\usepackage{hyperref}
\DeclareUrlCommand\emailaddrUrl{\urlstyle{same}}
\DeclareRobustCommand{\emailaddr}[1]{\emailaddrUrl{#1}}
\usepackage{xcolor}

\makeatletter
\newcommand{\V}[1]{\@ifundefined{v@#1}{\PackageError{numbers}{Undefined number key #1}{}\textbf{??#1??}}{\@nameuse{v@#1}}}
\makeatother
\input{generated/numbers}
\newcommand{\numword}[1]{\ifcase\numexpr#1\relax zero\or one\or two\or three\or four\or five\or six\or seven\or eight\or nine\else#1\fi}
\newcommand{\Numword}[1]{\ifcase\numexpr#1\relax Zero\or One\or Two\or Three\or Four\or Five\or Six\or Seven\or Eight\or Nine\else#1\fi}
\newcommand{\numtimes}[1]{\ifcase\numexpr#1\relax zero times\or once\or twice\else\numword{#1} times\fi}
\newtheorem{proposition}{Proposition}

\hypersetup{hidelinks}

\newcommand{\safeincludegraphics}[2][]{%
	\IfFileExists{#2}{\includegraphics[#1]{#2}}{%
		\fbox{\parbox[c][0.14\textheight][c]{0.88\linewidth}{\centering Missing figure file:\\ \texttt{#2}}}}}

\usepackage[normalem]{ulem}   %
\newif\ifreview \reviewtrue
\ifreview
  
  \newcommand{\del}[1]{\textcolor{red}{\sout{#1}}}
  \newcommand{\note}[1]{\leavevmode{\color{blue}\textbf{[Note: }#1\textbf{]}}}   %
\else
  
  \newcommand{\del}[1]{}
  \newcommand{\note}[1]{}
\fi
\begin{document}
	\title{DJSCC-DiVeQ: Differentiable Hard Quantization for Constellation-Constrained Semantic Image Transmission%
		\thanks{This work has been submitted to the IEEE for possible publication. Copyright may be transferred without notice, after which this version may no longer be accessible. This work was supported by the National Natural Science Foundation of China under Grant 62531025. \textit{(Corresponding author: Chunjiang Ma.)}}}
	\author{Shenghang~Li, Chunjiang~Ma, Lei~Chen, Xiaomei~Tang, Feixue~Wang, Xuefei~Zhang, and Guoshun~Nan%
		\thanks{Shenghang Li, Chunjiang Ma, Lei Chen, Xiaomei Tang, and Feixue Wang are with the College of Electronic Science and Technology, National University of Defense Technology, Changsha 410073, China (e-mail: \emailaddr{lishenghang22@nudt.edu.cn}; \emailaddr{machunjiang13@nudt.edu.cn}; \emailaddr{chenlei1025@nudt.edu.cn}; \emailaddr{tangxiaomei@nudt.edu.cn}; \emailaddr{fxwang@nudt.edu.cn}).}%
		\thanks{Xuefei Zhang is with the School of Information and Communication Engineering, Beijing University of Posts and Telecommunications, Beijing 100876, China (e-mail: \emailaddr{zhangxuefei@bupt.edu.cn}).}%
		\thanks{Guoshun Nan is with the School of Cyberspace Security, Beijing University of Posts and Telecommunications, Beijing 100876, China (e-mail: \emailaddr{nanguo2021@bupt.edu.cn}).}}
	\maketitle

	\begin{abstract}
		Digital transceivers require deep joint source-channel coding (DeepJSCC) to map its continuous output onto standard constellation points by a hard decision. This nearest-neighbor decision is piecewise constant: its gradient vanishes almost everywhere, so the loss gradient cannot reach the encoder. Existing methods use surrogate gradients, sampling, or learned constellations, leading to gradient mismatch, training--inference mismatch, or nonstandard constellations. We propose DJSCC-DiVeQ, which reparameterizes the hard decision via differentiable vector quantization (DiVeQ): its output is the input plus the quantization error. Detaching the error's direction routes gradients through its magnitude. The quantizer outputs exact constellation points at inference and perturbs only the error direction during training. We derive a closed-form expected surrogate Jacobian and verify it on trained models. At zero perturbation variance, it removes the gradient component along the quantization error; as the variance grows, it approaches the straight-through estimator (STE). Trained on CIFAR-10 and tested on CIFAR-10.1 over Gaussian channels, DJSCC-DiVeQ on average outperforms DeepJSCC-Q, STE, Gumbel-Softmax, the rotation trick, and a conventional separation-based scheme for all four modulations, without a cliff effect. With 16QAM, it shares the STE's hard-decision forward pass yet performs better, showing that how the gradient passes through the hard decision affects reconstruction quality.
	\end{abstract}
	\begin{IEEEkeywords}
		Constellation constraint, deep joint source-channel coding, differentiable vector quantization, digital modulation, semantic communications.
	\end{IEEEkeywords}

\section{Introduction}
\label{sec:intro}
Semantic communications no longer treat error-free bit-level reproduction as the sole objective; instead, they prioritize the information most relevant to the task at the receiver, which offers a new way to improve communication efficiency~\cite{ref:BeyondBits}. In wireless image transmission, deep joint source-channel coding (DeepJSCC)~\cite{ref:DeepJSCC} uses neural networks to map image pixel values to complex-valued channel symbols, and the receiver reconstructs the image directly from the noisy symbols. Compared with conventional separation-based digital schemes, DeepJSCC achieves higher reconstruction quality at low signal-to-noise ratios (SNRs) and with limited bandwidth. Moreover, as the SNR varies, it avoids the cliff effect of separation-based schemes, which break down completely once the SNR falls below the decoding threshold~\cite{ref:DeepJSCC}. Subsequent work introduced components such as attention modules that adapt the features to the SNR~\cite{ref:ADJSCC}, further improving the reconstruction quality and the adaptability to channel conditions.

However, the encoders of these methods output continuous values, which are transmitted directly as channel symbols. Such signals have a high peak-to-average power ratio (PAPR), which may limit their practical application~\cite{ref:PAPR}. More importantly, existing digital transceivers can transmit only a finite set of constellation points, and systems that take continuous values as channel inputs are difficult to integrate with such transceivers. For DeepJSCC to be used in digital systems, the encoder output must therefore fall on a finite set of constellation points.

The difficulty in constellation-constrained semantic communications is that the hard decision on the constellation is not differentiable, which hinders end-to-end training. The decision that maps a continuous value to the nearest constellation point is constant within each decision region. Its gradient is therefore zero almost everywhere, and the reconstruction error cannot propagate back through the decision to the encoder. Existing methods roughly follow three approaches. The first keeps the hard decision in the forward pass and computes the gradient through another mapping in the backward pass. For example, the straight-through estimator (STE)~\cite{ref:STE} treats the Jacobian of the decision as the identity matrix, and DeepJSCC-Q~\cite{ref:DeepJSCCQ} uses a softmax-based soft assignment~\cite{ref:SoftToHard}; in both cases, the forward and backward passes use two different mappings. The second replaces the decision during training with probabilistic sampling~\cite{ref:JCM,ref:DeepSCM} relaxed by Gumbel-Softmax~\cite{ref:Gumbel} or with additive uniform noise~\cite{ref:MDJCM}, which means that training and inference use different mappings. The third bypasses the decision on a standard constellation. Some methods of this kind quantize the features into codebook indices or bits and then pass them to a conventional digital link~\cite{ref:VQDeepSC,ref:sDAC}, which excludes the constellation mapping from end-to-end training. Others learn the constellation jointly with the network~\cite{ref:OShea,ref:ConstDesign,ref:DJSCCC}, so the transmitter no longer uses a standard constellation. It thus remains an open question how to train the system end to end while keeping the hard decision on a standard constellation. To this end, the gradient should pass through this decision in a way that reflects the geometry of the quantization error. Section~\ref{sec:related} reviews these studies in more detail.

To address this problem, we propose DJSCC-DiVeQ, a DeepJSCC scheme based on differentiable vector quantization (DiVeQ). It rests on two design choices. First, the constellation is fixed to a standard digital modulation constellation. The transmitter applies a nearest-neighbor hard decision to each complex symbol produced by the encoder, so the modulator outputs constellation points at inference. The symbols of each image are then multiplied by a common gain to meet the average power constraint. Because the constellation shape stays unchanged and only the overall amplitude varies from image to image, an existing digital modulator can be used, followed by a per-image gain. Second, to enable end-to-end training, we adopt DiVeQ~\cite{ref:DiVeQ}. It writes the quantizer output as the sum of the input and the quantization error, applies a stop-gradient to the direction of the error, and passes the gradient back to the encoder through the magnitude of the error. As a result, training involves neither a soft approximation of the hard decision nor probabilistic sampling of constellation points, and the quantizer has no trainable parameters and needs no auxiliary loss.

To show how DiVeQ passes the gradient through the hard decision, we analyze its backward path. During training, DiVeQ adds isotropic directional noise to the quantization error, so the surrogate Jacobian of the quantizer is random. We derive its expectation over the directional noise in closed form. This result shows that the gradient component along the direction of the quantization error is removed entirely when the directional-noise variance is zero. Thus, unlike the STE update, the DiVeQ update does not keep pushing the encoder output toward the decision boundary. As the variance grows, more of this component is retained, and in expectation the backward pass approaches the STE, while the training-time forward pass deviates further from the hard decision. We verify this result by automatic differentiation on trained models and report the operating points of the backward path for each modulation under the selected parameters.

The main contributions of this paper are as follows. First, we apply DiVeQ to constellation-constrained digital DeepJSCC and realize an end-to-end trainable nearest-neighbor hard decision on standard constellations. The transmitter outputs standard constellation points and adjusts only the overall amplitude per image, which makes it compatible with existing digital modulators. Second, we derive the expected surrogate Jacobian of DiVeQ in closed form, together with an upper bound on the training-time forward deviation from the hard decision, and we verify the Jacobian on trained models. This analysis shows how the directional noise acts on the forward and backward passes simultaneously, and it clarifies how DiVeQ differs from the STE in the gradient path. Third, we train on CIFAR-10 and test on CIFAR-10.1, and we compare the proposed method with DeepJSCC-Q, STE, Gumbel-Softmax, and the rotation trick~\cite{ref:RotTrick} over the additive white Gaussian noise (AWGN) channel with four modulations. All methods use the same encoder and decoder architectures, training settings, and random seeds. The proposed method achieves higher average reconstruction quality than DeepJSCC-Q, STE, Gumbel-Softmax, and the rotation trick for all four modulations. It also outperforms a separation-based scheme that combines Better Portable Graphics (BPG) compression with 5G NR low-density parity-check (LDPC) codes.

The rest of this paper is organized as follows. Section~\ref{sec:related} reviews related work. Section~\ref{sec:system} describes the system model. Section~\ref{sec:scheme} presents the DiVeQ-based differentiable hard quantization and analyzes its backward path. Section~\ref{sec:results} reports the experimental results, including a verification of the backward path under the selected parameters. Section~\ref{sec:conclusion} concludes the paper. The proof of the proposition, the selection of $\sigma_v^2$, the implementation details of the benchmarks, and additional results are given in the Supplementary Material. Table~\ref{tab:notation} lists the main symbols used in this paper.

\section{Related Work}
\label{sec:related}
\subsection{Digital DeepJSCC}
Digital schemes that use a fixed constellation fall roughly into two categories according to where the discretization takes place.

The first category constrains the encoder output directly to the constellation. DeepJSCC-Q~\cite{ref:DeepJSCCQ} appends a soft-to-hard quantization layer~\cite{ref:SoftToHard} to the encoder. Let a complex symbol produced by the encoder be represented as a two-dimensional vector $\mathbf{u}$, and let the constellation points be $\mathbf{c}_1,\ldots,\mathbf{c}_M$. The layer takes the nearest constellation point in the forward pass, whereas the backward pass uses the soft approximation
\begin{equation}
	\tilde{\mathbf{u}}=\sum_{m=1}^{M}\frac{e^{-\sigma_q\|\mathbf{u}-\mathbf{c}_m\|_2^2}}{\sum_{\ell=1}^{M}e^{-\sigma_q\|\mathbf{u}-\mathbf{c}_\ell\|_2^2}}\,\mathbf{c}_m .
	\label{eq:intro_softq}
\end{equation}

The hardness parameter $\sigma_q$ increases gradually during training so that $\tilde{\mathbf{u}}$ approaches the hard decision, and the training loss includes an additional Kullback--Leibler (KL) regularization term that encourages all constellation points to be used. Joint coding-modulation (JCM)~\cite{ref:JCM} lets the encoder output the probabilities of the constellation points, draws the transmitted symbols by Gumbel-Max sampling, and uses the Gumbel-Softmax approximation~\cite{ref:Gumbel} in the backward pass. A follow-up study applies this probabilistic modulation to superposition coded modulation over broadcast channels~\cite{ref:DeepSCM}. MDJCM~\cite{ref:MDJCM} views modulation as finite and scaled quantization. It replaces the non-differentiable modulation with additive uniform noise during training and then fine-tunes the receiver with the STE, so that a single model supports multiple modulation orders.

The second category first discretizes the features into codebook indices or bits and then passes them to a conventional digital link. Vector quantization (VQ) is a common choice~\cite{ref:VQDeepSC,ref:ESCMVQ,ref:VQDSCR}: the transmitter and receiver share a codebook, only the codeword indices are transmitted, and the gradient usually bypasses the quantization through the STE. These studies differ in emphasis: some model index or bit errors as a discrete channel and inject them during training~\cite{ref:ESCMVQ}, and others target orthogonal frequency division multiplexing (OFDM) transmission~\cite{ref:VQDSCR}. The sDAC scheme~\cite{ref:sDAC} inserts a learnable digital-analog conversion module between an analog semantic codec and a bit link, and it abstracts the bit link as a binary symmetric channel during training. The sDMCM scheme~\cite{ref:sDMCM}, which involves no learning, maps quantized integers to PAM/QAM constellation points according to their values, so that the effect of channel noise on the semantic values is nearly linear.

\subsection{Learnable Constellations}
Another line of work learns the constellation itself jointly with the network. O'Shea and Hoydis~\cite{ref:OShea} view a communication system as an autoencoder whose transmitter and receiver are trained jointly end to end, so the positions of the signal points are determined by training. Stark et al.~\cite{ref:Stark} and Ait Aoudia and Hoydis~\cite{ref:Aoudia} jointly learn the geometry of the constellation and the usage probabilities of its points. In DeepJSCC, Wang et al.~\cite{ref:ConstDesign} learn decision thresholds or irregular constellation points, with the hard decision in the forward pass and a soft assignment via a distance-based softmax in the backward pass. DJSCC-C~\cite{ref:DJSCCC} trains the coordinates of the constellation points in a system discretized by Gumbel-Softmax, DeepJSCC-Q~\cite{ref:DeepJSCCQ} also provides a learnable-constellation extension, and Zhang et al.~\cite{ref:DLMSC} adapt the constellation to the distribution of the encoder output. This line of work can bring performance gains~\cite{ref:DeepJSCCQ,ref:ConstDesign}, but the transmitter then no longer uses a standard modulation constellation, which makes it difficult to reuse existing modulators directly.

\subsection{Differentiable Discretization Methods}
Machine learning offers several ways to handle the non-differentiability of discretization. They differ in whether the training-time forward pass uses the hard decision or a soft approximation, in how the backward pass estimates the gradient, and in whether noise is injected. The STE~\cite{ref:STE} uses the hard decision in the forward pass and sets the Jacobian to the identity matrix in the backward pass. VQ-VAE~\cite{ref:VQVAE} uses the STE to bypass the selection of the nearest codeword and adds a codebook loss and a commitment loss. Soft-to-hard quantization~\cite{ref:SoftToHard} replaces the hard decision with a soft assignment during training and gradually anneals it to the hard decision. Gumbel-Softmax~\cite{ref:Gumbel} replaces categorical sampling with a continuous relaxation controlled by a temperature. The rotation trick~\cite{ref:RotTrick} takes the nearest codeword in the forward pass and propagates the gradient back through a linear transformation that rotates and rescales the input onto that codeword. NSVQ~\cite{ref:NSVQ} writes quantization as ``input plus quantization error'' and replaces the error with a noise vector of the same magnitude and a random direction. DiVeQ~\cite{ref:DiVeQ} keeps the direction of the error itself, adds noise only to this direction, and applies a stop-gradient; at inference, it is exactly the nearest-neighbor hard decision, and it needs no auxiliary loss. Most of these methods were proposed for vector quantization or learned compression. When they are applied to a fixed modulation constellation, two questions arise: whether the training-time forward pass is consistent with the hard decision at inference, and whether the backward pass exploits the geometry of the quantization error. This work keeps the standard constellation fixed and addresses both questions with DiVeQ. The variance of the directional noise controls how far the training-time forward pass deviates from the hard decision, and the backward pass propagates the gradient according to the geometry of the quantization error.

\section{System Model}
\label{sec:system}
\begin{figure*}[!t]
	\centering
	\safeincludegraphics[width=0.95\textwidth]{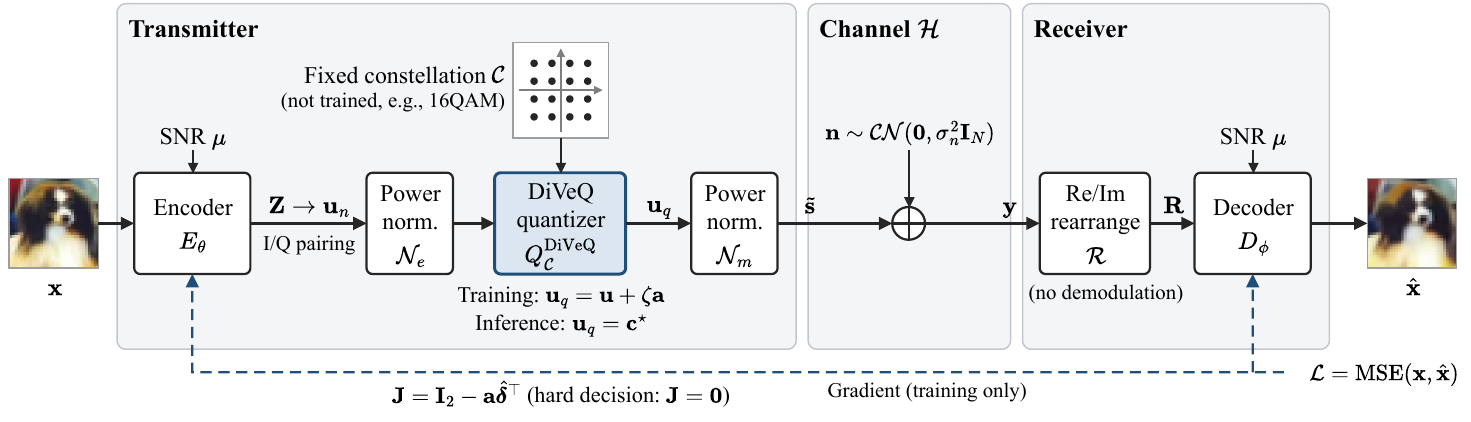}
	\caption{Block diagram of DJSCC-DiVeQ. Solid lines denote forward signals, dashed lines denote the gradient path during training, and $\mu$ denotes the SNR. The example shows a CIFAR-10 image and its reconstruction by the proposed method with BPSK at 10~dB.}
	\label{fig:system_model}
\end{figure*}

Fig.~\ref{fig:system_model} shows the overall pipeline. The encoder maps an image to continuous features; pairs of features form complex symbols, which are quantized onto a standard constellation, power-normalized, and sent through the channel; and the decoder reconstructs the image directly from the noisy symbols.

\begin{table}[!t]
	\caption{Notation and Main Symbols}
	\label{tab:notation}
	\centering
	\footnotesize
	\renewcommand{\arraystretch}{1.12}
	\begin{tabular}{@{}p{0.27\columnwidth}p{0.67\columnwidth}@{}}
		\toprule
		Symbol & Meaning \\
		\midrule
		Boldface letters & Vectors, matrices, and tensors \\
		$\mathbf{I}_n$ & $n\times n$ identity matrix \\
		$(\cdot)^{\top}$, $\|\cdot\|_2$ & Transpose and Euclidean norm \\
		$\mathbb{E}[\cdot]$ & Expectation \\
		$\mathcal{N}(\cdot,\cdot)$, $\mathcal{CN}(\cdot,\cdot)$ & Real Gaussian and circularly symmetric complex Gaussian distributions \\
		$\mathcal{U}(a,b)$ & Uniform distribution on $[a,b]$ \\
		\midrule
		$\mathbf{x}$, $\hat{\mathbf{x}}$ & Input and reconstructed images \\
		$H,W,C$ & Image height, width, and number of color channels \\
		$E_{\theta}$, $D_{\phi}$ & Encoder and decoder \\
		$\mu$ & SNR (dB) known at both the transmitter and the receiver \\
		$C_e,H_e,W_e$ & Number of channels, height, and width of the encoder output \\
		$N$, $\eta$ & Number of complex symbols per image and bandwidth compression ratio \\
		$\mathcal{C}$, $M$ & Constellation (codebook) and number of constellation points \\
		$P$, $\alpha$ & Average transmit power and scaling factor of the per-image normalization after modulation \\
		$\sigma_n^2$ & Channel noise power per complex symbol \\
		$\mathbf{u}$, $\mathbf{u}_q$ & Quantizer input and output (two-dimensional vectors) \\
		$\mathbf{c}^\star$ & Nearest constellation point to $\mathbf{u}$ \\
		$\boldsymbol{\delta}$, $\zeta$, $\hat{\boldsymbol{\delta}}$ & Quantization error $\mathbf{c}^\star-\mathbf{u}$, its magnitude, and its direction \\
		$\sigma_v^2$, $\mathbf{a}$ & Directional-noise variance and stop-gradient direction vector \\
		$\mathbf{J}$ & Surrogate Jacobian of the quantizer \\
		$\kappa$, $f(\kappa)$ & Dimensionless ratio $\zeta/\sigma_v$ and mean resultant length \\
		\bottomrule
	\end{tabular}
\end{table}

\subsection{Encoder, Decoder, and Complex Symbols}
\begin{figure}[!t]
	\centering
	\safeincludegraphics[width=0.48\textwidth]{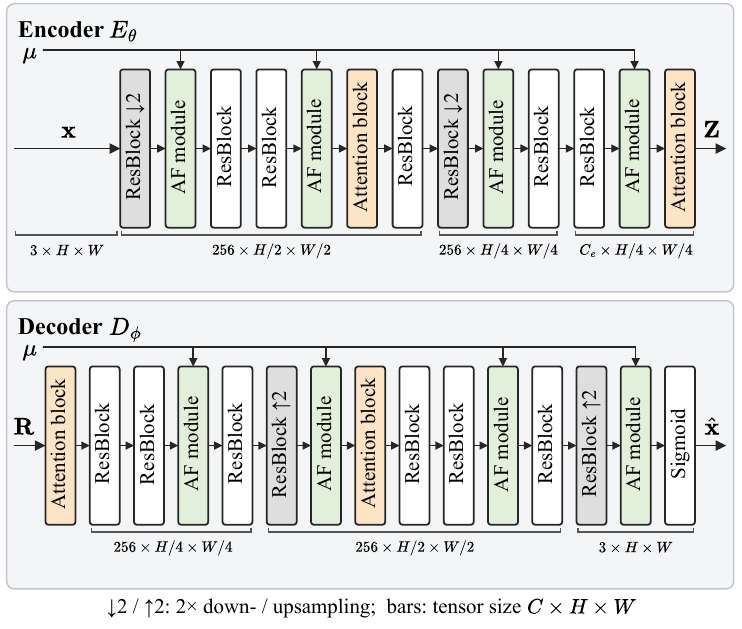}
	\caption{Architectures of the encoder and decoder. The AF modules reweight the channels according to the SNR and the feature statistics.}
	\label{fig:codec_arch}
\end{figure}

Given an image $\mathbf{x}\in[0,1]^{C\times H\times W}$ and the SNR $\mu$ (in dB), the encoder $E_{\theta}$ outputs the feature tensor
\begin{equation}
	\mathbf{Z}=E_{\theta}(\mathbf{x},\mu)\in\mathbb{R}^{C_e\times H_e\times W_e}.
\end{equation}
Fig.~\ref{fig:codec_arch} shows the architectures of the encoder and decoder. The encoder consists of residual blocks and attention blocks~\cite{ref:CompressAI}; two of the residual blocks downsample with stride 2, so that $H_e=H/4$ and $W_e=W/4$. To let a single model adapt to different SNRs, four attention feature (AF) modules~\cite{ref:ADJSCC} are inserted into the encoder. The decoder $D_{\phi}$ mirrors the encoder: it restores the resolution with two upsampling residual blocks, also contains four AF modules, and outputs the pixel values through a sigmoid.

After the feature tensor $\mathbf{Z}$ is flattened, each pair of adjacent elements forms the I and Q components of a complex symbol, yielding $N=C_eH_eW_e/2$ two-dimensional vectors $\mathbf{u}_n\in\mathbb{R}^2$, $n=1,\ldots,N$. The bandwidth compression ratio is defined as the number of complex symbols per source dimension (one color component of one pixel):
\begin{equation}
	\eta=\frac{N}{HWC}.
	\label{eq:bandwidth_ratio}
\end{equation}

Before quantization, the encoder output is power-normalized per image so that the average energy per complex symbol is $P$:
\begin{equation}
	\mathbf{u}_n\leftarrow\sqrt{NP}\,\frac{\mathbf{u}_n}{\big(\sum_{n'=1}^{N}\|\mathbf{u}_{n'}\|_2^2\big)^{1/2}} .
	\label{eq:enc_norm}
\end{equation}
We set $P=1$, which equals the average energy of the constellation.

\subsection{Constellation Codebook and Quantization Interface}
We treat the constellation as a fixed two-dimensional codebook
\begin{equation}
	\mathcal{C}=\{\mathbf{c}_1,\ldots,\mathbf{c}_M\}\subset\mathbb{R}^2,\qquad \frac{1}{M}\sum_{m=1}^{M}\|\mathbf{c}_m\|_2^2=1 .
	\label{eq:sys_codebook}
\end{equation}
QPSK, 16QAM, and 64QAM ($M=4,16,64$) use standard square QAM constellations: the coordinates on each axis take values in $\{\pm1,\pm3,\ldots,\pm(\sqrt{M}-1)\}$ and are then normalized as in \eqref{eq:sys_codebook}. BPSK uses only the I axis, with $\mathcal{C}=\{(1,0),(-1,0)\}$. At inference, the transmitter applies the nearest-neighbor hard decision to each $\mathbf{u}_n$ and obtains the nearest constellation point $\mathbf{c}^\star$:
\begin{equation}
	Q_{\mathcal{C}}(\mathbf{u})=\mathbf{c}^\star=\mathbf{c}_{m^\star},\qquad m^\star=\arg\min_{m}\|\mathbf{u}-\mathbf{c}_m\|_2 .
	\label{eq:hard_quant_model}
\end{equation}
During training, the quantizer is the DiVeQ quantizer of Section~\ref{sec:scheme}, and its output is denoted by $\mathbf{u}_q$.

\subsection{Per-Image Power Normalization After Modulation}
After quantization, each two-dimensional vector $\mathbf{u}_{q,n}=[u_{q,n}^{(I)},u_{q,n}^{(Q)}]^{\top}$ forms a complex symbol $s_n=u_{q,n}^{(I)}+\mathrm{j}\,u_{q,n}^{(Q)}$, and we write $\mathbf{s}=[s_1,\ldots,s_N]^{\top}$. Before transmission, the symbol sequence of each image is scaled once more as a whole to satisfy the average power constraint:
\begin{equation}
	\tilde{\mathbf{s}}=\alpha\,\mathbf{s},\qquad \alpha=\frac{\sqrt{NP}}{\|\mathbf{s}\|_2}.
	\label{eq:modem_norm}
\end{equation}
At inference, every $s_n$ is a constellation point, so the transmitted symbols are $\alpha\mathbf{c}_m$. Because the standard constellation is only scaled per image and keeps its shape, the transmitter can be realized with an existing digital modulator followed by a per-image gain. The measured mean of $\alpha$ is reported in Section~\ref{app:extra} of the Supplementary Material. All learned methods compared in this paper use this normalization.

\subsection{Channel and Receiver}
The normalized symbols pass through an AWGN channel:
\begin{equation}
	\mathbf{y}=\tilde{\mathbf{s}}+\mathbf{n},\qquad \mathbf{n}\sim\mathcal{CN}(\mathbf{0},\sigma_n^2\mathbf{I}_N),
	\label{eq:awgn_system}
\end{equation}
with the SNR given by $10\log_{10}(P/\sigma_n^2)$~dB. The receiver arranges the real and imaginary parts $[\Re\{y_n\},\Im\{y_n\}]^{\top}$ of each received symbol back into a $C_e\times H_e\times W_e$ tensor $\mathbf{R}$ in the order used at the transmitter, and the decoder reconstructs the image as
\begin{equation}
	\hat{\mathbf{x}}=D_{\phi}(\mathbf{R},\mu).
	\label{eq:decoder_system}
\end{equation}

\subsection{Training Objective}
Denote by $\mathcal{N}_e$ the normalization of the encoder output in \eqref{eq:enc_norm}, by $Q^{\mathrm{DiVeQ}}_{\mathcal{C}}$ the quantizer, by $\mathcal{N}_m$ the normalization after modulation in \eqref{eq:modem_norm}, by $\mathcal{H}$ the channel, and by $\mathcal{R}$ the rearrangement of the real and imaginary parts. The whole system can then be written as
\begin{equation}
	\hat{\mathbf{x}}=D_{\phi}\Big(\mathcal{R}\big(\mathcal{H}\big(\mathcal{N}_m\big(Q^{\mathrm{DiVeQ}}_{\mathcal{C}}\big(\mathcal{N}_e(E_{\theta}(\mathbf{x},\mu))\big)\big)\big)\big),\mu\Big).
	\label{eq:full_system}
\end{equation}
The training loss $\mathcal{L}$ is the mean squared error (MSE):
\begin{equation}
	\min_{\theta,\phi}\;\mathbb{E}\!\left[\frac{1}{HWC}\|\mathbf{x}-\hat{\mathbf{x}}\|_2^2\right] .
	\label{eq:sys_objective}
\end{equation}

\section{{\upshape DiVeQ}-Based Differentiable Hard Quantization}
\label{sec:scheme}
The hard decision in \eqref{eq:hard_quant_model} is constant within each decision region; its Jacobian with respect to $\mathbf{u}$ is therefore zero inside the region, and the error cannot propagate through it back to the encoder. For the backward pass, we seek a surrogate gradient that reflects the geometry of the quantization error, while keeping both the constellation and the nearest-neighbor hard decision at inference unchanged. DiVeQ~\cite{ref:DiVeQ} meets these requirements, so we adopt it as the quantizer. The quantizer has no trainable parameters, and no auxiliary losses, such as the codebook and commitment losses~\cite{ref:VQVAE}, are added during training.

\subsection{Reparameterized Forward Pass}
For a two-dimensional vector $\mathbf{u}$ produced by the encoder, let $\mathbf{c}^\star=Q_{\mathcal{C}}(\mathbf{u})$ be its nearest constellation point, and define the quantization error, its magnitude, and its direction as
\begin{equation}
	\boldsymbol{\delta}=\mathbf{c}^\star-\mathbf{u},\qquad \zeta=\|\boldsymbol{\delta}\|_2,\qquad \hat{\boldsymbol{\delta}}=\boldsymbol{\delta}/\zeta .
	\label{eq:diveq_d}
\end{equation}
During training, DiVeQ adds isotropic directional noise $\mathbf{v}\sim\mathcal{N}(\mathbf{0},\sigma_v^2\mathbf{I}_2)$ to the quantization error and keeps only the direction of the sum:
\begin{equation}
	\mathbf{a}=\mathrm{sg}\!\left[\frac{\boldsymbol{\delta}+\mathbf{v}}{\|\boldsymbol{\delta}+\mathbf{v}\|_2+\varepsilon}\right],
	\label{eq:diveq_a}
\end{equation}
where $\mathrm{sg}[\cdot]$ denotes the stop-gradient operator (the identity in the forward pass and a zero gradient in the backward pass), and $\varepsilon=10^{-8}$ prevents division by zero. The quantizer output is
\begin{equation}
	\mathbf{u}_q=\mathbf{u}+\zeta\,\mathbf{a}.
	\label{eq:diveq_forward}
\end{equation}
At inference, no directional noise is added and $\mathbf{a}=\boldsymbol{\delta}/(\zeta+\varepsilon)$, so that
\begin{equation}
	\mathbf{u}_q=\mathbf{u}+\frac{\zeta}{\zeta+\varepsilon}\,\boldsymbol{\delta}\approx\mathbf{c}^\star ,
	\label{eq:diveq_inference}
\end{equation}
where the two sides differ by at most $\varepsilon$; that is, the output at inference is the result of the nearest-neighbor hard decision.

\begin{figure}[!t]
	\centering
	\includegraphics{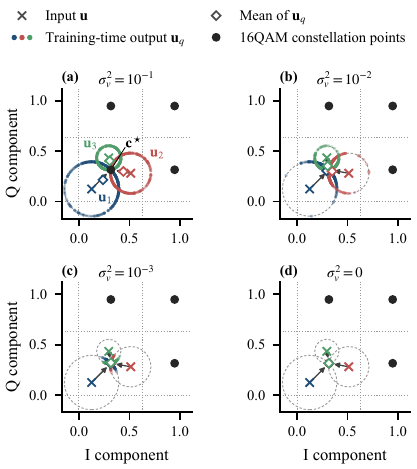}
	\caption{Training-time outputs of the DiVeQ quantizer on the 16QAM constellation for different values of $\sigma_v^2$. Arrows denote the quantization error $\boldsymbol{\delta}$, and dotted lines denote the decision boundaries.}
	\label{fig:diveq}
\end{figure}

During training, by contrast, the output lies on the circle of radius $\zeta$ centered at $\mathbf{u}$, with its direction distributed around $\hat{\boldsymbol{\delta}}$, and the concentration of this distribution is determined by the dimensionless ratio $\kappa=\zeta/\sigma_v$. As Fig.~\ref{fig:diveq} shows, when $\sigma_v^2$ is large, $\mathbf{u}_q$ spreads over the entire circle; as $\sigma_v^2$ decreases, $\mathbf{u}_q$ concentrates around $\mathbf{c}^\star$.

\subsection{Analysis of the Backward Path}
\label{subsec:backward}
Inside a decision region, $\mathbf{c}^\star$ does not change with $\mathbf{u}$, the direction $\mathbf{a}$ is detached by the stop-gradient, and $\partial\zeta/\partial\mathbf{u}=-\hat{\boldsymbol{\delta}}^{\top}$. The Jacobian of the quantizer output with respect to its input is therefore
\begin{equation}
	\mathbf{J}=\frac{\partial\mathbf{u}_q}{\partial\mathbf{u}}=\mathbf{I}_2-\mathbf{a}\hat{\boldsymbol{\delta}}^{\top},\qquad \zeta>0 .
	\label{eq:diveq_jac}
\end{equation}
During training, $\mathbf{J}$ takes the place of the Jacobian of the hard decision in passing the gradient back to the encoder, and we call it the surrogate Jacobian. Because the direction $\mathbf{a}$ varies with the directional noise, $\mathbf{J}$ is a random matrix. The following proposition gives its expectation over the directional noise.

\begin{proposition}
	\label{prop:EJ}
	Let $\sigma_v>0$, let $\mathbf{u}$ be an input with $\zeta>0$, and let $\mathbf{c}^\star$ be the constellation point selected by \eqref{eq:hard_quant_model}. Neglecting $\varepsilon$, the expectation of the surrogate Jacobian over the directional noise $\mathbf{v}\sim\mathcal{N}(\mathbf{0},\sigma_v^2\mathbf{I}_2)$ is given by
	\begin{equation}
		\mathbb{E}_{\mathbf{v}}[\mathbf{J}]=\mathbf{I}_2-f(\kappa)\,\hat{\boldsymbol{\delta}}\hat{\boldsymbol{\delta}}^{\top},\qquad \kappa=\frac{\zeta}{\sigma_v},
		\label{eq:EJ}
	\end{equation}
	where
	\begin{equation}
		f(\kappa)=\frac{\kappa}{2}\sqrt{\frac{\pi}{2}}\,e^{-\kappa^2/4}\left[I_0\!\left(\frac{\kappa^2}{4}\right)+I_1\!\left(\frac{\kappa^2}{4}\right)\right],
		\label{eq:fkappa}
	\end{equation}
	and $I_0$ and $I_1$ are the modified Bessel functions of the first kind. Moreover, $f$ is strictly increasing on $(0,\infty)$, with $\lim_{\kappa\to0}f(\kappa)=0$ and $\lim_{\kappa\to\infty}f(\kappa)=1$.
\end{proposition}

The proof of Proposition~\ref{prop:EJ} proceeds as follows. By \eqref{eq:diveq_jac}, $\mathbb{E}[\mathbf{J}]=\mathbf{I}_2-\mathbb{E}[\mathbf{a}]\hat{\boldsymbol{\delta}}^{\top}$, so it suffices to find $\mathbb{E}[\mathbf{a}]$. Choosing coordinates such that $\hat{\boldsymbol{\delta}}=\mathbf{e}_1$, we have $\mathbf{X}=(\boldsymbol{\delta}+\mathbf{v})/\sigma_v\sim\mathcal{N}(\kappa\mathbf{e}_1,\mathbf{I}_2)$ and $\mathbf{a}=\mathbf{X}/\|\mathbf{X}\|_2$. Since the distribution of $\mathbf{X}$ is symmetric about the $\mathbf{e}_1$ axis, $\mathbb{E}[\mathbf{a}]$ points in the direction of $\hat{\boldsymbol{\delta}}$, and its length $f(\kappa)=\mathbb{E}[X_1/\|\mathbf{X}\|_2]$ is exactly the mean resultant length of the two-dimensional projected normal distribution. Its closed form is given in Eqs.~(3)--(4) on p.~370 of Kendall~\cite{ref:Kendall}. The complete proof is given in Section~\ref{app:proof} of the Supplementary Material.

Proposition~\ref{prop:EJ} shows how $\sigma_v^2$ changes the backward path. For a fixed upstream gradient $\mathbf{g}=\partial\mathcal{L}/\partial\mathbf{u}_q$, the expected gradient passed back to the encoder is
\begin{equation}
	\mathbb{E}_{\mathbf{v}}[\mathbf{J}]^{\top}\mathbf{g}=\mathbf{g}-f(\kappa)\,\hat{\boldsymbol{\delta}}\big(\hat{\boldsymbol{\delta}}^{\top}\mathbf{g}\big)=\mathbf{g}_{\perp}+\big(1-f(\kappa)\big)\,\mathbf{g}_{\parallel},
	\label{eq:Egrad}
\end{equation}
where $\mathbf{g}_{\parallel}=\hat{\boldsymbol{\delta}}(\hat{\boldsymbol{\delta}}^{\top}\mathbf{g})$ and $\mathbf{g}_{\perp}=\mathbf{g}-\mathbf{g}_{\parallel}$ are the components of $\mathbf{g}$ along $\hat{\boldsymbol{\delta}}$ and perpendicular to $\hat{\boldsymbol{\delta}}$, respectively. Thus, $\mathbf{g}_{\perp}$ is passed back unchanged, whereas $\mathbf{g}_{\parallel}$ is multiplied by $1-f(\kappa)$. As $\sigma_v\to0$ ($\kappa\to\infty$), $f\to1$: $\mathbf{g}_{\parallel}$ is removed entirely, only $\mathbf{g}_{\perp}$ remains, and $\mathbb{E}[\mathbf{J}]\to\mathbf{I}_2-\hat{\boldsymbol{\delta}}\hat{\boldsymbol{\delta}}^{\top}$, which is the projection onto the direction orthogonal to $\hat{\boldsymbol{\delta}}$. As $\sigma_v\to\infty$ ($\kappa\to0$), $f\to0$: $\mathbf{g}_{\parallel}$ is fully retained as well, $\mathbf{g}$ is passed back unchanged, and $\mathbb{E}[\mathbf{J}]\to\mathbf{I}_2$, which is the STE. The variance $\sigma_v^2$ determines, through $\kappa=\zeta/\sigma_v$, how much of $\mathbf{g}_{\parallel}$ is retained, and this fraction differs from symbol to symbol. For a given $\sigma_v^2$, the backward pass is closer to the STE for symbols near their constellation points (small $\zeta$) and closer to the projection for symbols far from them.

\begin{figure}[!t]
	\centering
	\includegraphics{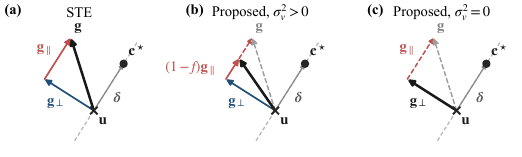}
	\caption{Decomposition of the upstream gradient $\mathbf{g}$ in one decision region and the gradient passed back to the encoder: (a) STE; (b) proposed method with $\sigma_v^2>0$ (here $f=0.5$); (c) proposed method with $\sigma_v^2=0$.}
	\label{fig:gpar}
\end{figure}

Fig.~\ref{fig:gpar} compares three cases in one decision region. The STE passes back the entire gradient $\mathbf{g}$. With $\sigma_v^2>0$, $\mathbf{g}_{\parallel}$ shrinks to $(1-f)\mathbf{g}_{\parallel}$ in expectation. With $\sigma_v^2=0$, we have $\mathbf{a}=\hat{\boldsymbol{\delta}}$, so the training-time output equals $\mathbf{c}^\star$, and the backward pass is exactly the projection, which passes back only $\mathbf{g}_{\perp}$.

Whether $\mathbf{g}_{\parallel}$ is passed back determines how $\mathbf{u}$ moves. Consider the STE first. Since $\mathbf{g}$ is computed at $\mathbf{c}^\star$, it does not change while $\mathbf{u}$ moves inside the decision region, and the update keeps pushing $\mathbf{u}$ along $-\mathbf{g}$. In an inner region, $\mathbf{u}$ eventually crosses the decision boundary. If the transmitted point preferred by the decoder lies between two constellation points, $\mathbf{u}$ moves back and forth across the boundary, just as weights oscillate in quantization-aware training~\cite{ref:Oscill}. An outermost region has no boundary on its outer side, so an outward update pushes $\mathbf{u}$ farther and farther away while the transmitted point stays the same.

Now consider the projection. The component $\mathbf{g}_{\parallel}$ is the one that pushes $\mathbf{u}$ toward or away from $\mathbf{c}^\star$. Without it, the distance $\zeta$ from $\mathbf{u}$ to $\mathbf{c}^\star$ does not change to first order. The update only rotates $\mathbf{u}$ about $\mathbf{c}^\star$ and vanishes once $\hat{\boldsymbol{\delta}}$ is aligned with $\mathbf{g}$, so $\mathbf{u}$ is no longer pushed steadily toward the boundary or away from the constellation. The case $\sigma_v^2>0$ lies between the two.

The above describes the update of a single symbol for a fixed $\mathbf{g}$. During training, however, all symbols share the encoder parameters, so $\zeta$ changes as well; when $\zeta$ is large, the rotation itself can also carry $\mathbf{u}$ across the boundary. The encoder outputs can therefore still move to neighboring decision regions.

Equations~\eqref{eq:EJ} and \eqref{eq:Egrad} characterize the backward path of the quantizer itself: they average over the directional noise for a given $\mathbf{u}$ and upstream gradient $\mathbf{g}$, and they hold for any encoder and decoder. Section~\ref{subsec:verify} examines the backward path of each modulation under the selected $\sigma_v^2$.

\subsection{Forward Deviation From the Hard Decision}
\label{subsec:fwd}
Proposition~\ref{prop:EJ} also gives the position of the mean marked by diamonds in Fig.~\ref{fig:diveq}: $\mathbb{E}[\mathbf{u}_q]=\mathbf{u}+\zeta\,\mathbb{E}[\mathbf{a}]=\mathbf{u}+f(\kappa)\boldsymbol{\delta}$, i.e., the mean lies a fraction $f(\kappa)$ of the way from $\mathbf{u}$ to $\mathbf{c}^\star$. In the same way, the training-time forward deviation from the hard decision is obtained as
\begin{equation}
	\mathbb{E}_{\mathbf{v}}\|\mathbf{u}_q-\mathbf{c}^\star\|_2^2=2\zeta^2\big(1-f(\kappa)\big)=2\kappa^2\big(1-f(\kappa)\big)\,\sigma_v^2 .
	\label{eq:fwd_dev}
\end{equation}
Numerical evaluation shows that $2\kappa^2(1-f(\kappa))$ attains its maximum at $\kappa\approx\V{c6-gmax-k}$ and that this maximum does not exceed \V{c6-gmax} (Section~\ref{app:proof} of the Supplementary Material); hence, the mean squared deviation is at most $\V{c6-gmax}\,\sigma_v^2$. Thus, $\sigma_v^2$ acts on the forward and backward passes simultaneously: increasing $\sigma_v^2$ brings the backward pass closer to the STE and also moves the training-time forward pass further from the hard decision.

\section{Experimental Results}
\label{sec:results}

\subsection{Experimental Setup}
\label{subsec:setup}
The experiments were performed on a computer with an \V{hw-cpu} CPU and an \V{hw-gpu} GPU (\V{hw-gpu-mem}~GB). The learned methods were implemented in PyTorch~\V{sw-torch} (CUDA~\V{sw-cuda}), and the channel coding of the separation-based scheme was simulated on the CPU with Sionna~\cite{ref:Sionna}. Table~\ref{tab:exp_setting} summarizes the main settings.

\input{generated/tab_setup}

\subsubsection{Datasets}
The models were trained and selected on the CIFAR-10 dataset~\cite{ref:CIFAR10} and tested on the CIFAR-10.1 dataset~\cite{ref:CIFAR101,ref:TinyImages}. CIFAR-10 contains $32\times32$ color images from 10 classes. All \V{n-train} images of the official training set were used for training. From the \V{n-official-test} images of the official test set, we drew a stratified sample of \V{n-val} images (\V{n-val-pc} per class) as the validation set for model selection. CIFAR-10.1 was collected separately following the collection procedure of CIFAR-10. We used all \V{n-test} images (\V{n-test-pc} per class) of its v6 version as the test set for reporting results, and the separation-based scheme was also evaluated on these images. These images were used neither for training nor for model or parameter selection.

\subsubsection{Network Architecture and Training}
All methods use the encoder and decoder architectures described in Section~\ref{sec:system}. The encoder outputs a $\V{c-out}\times8\times8$ feature tensor whose elements are paired into $N=\V{k-sym}$ complex symbols, corresponding to a bandwidth compression ratio of $\eta=5/12$. Section~\ref{subsec:robust} additionally considers compression ratios of 1/6 and 1/4 with 16QAM; all other experiments use a compression ratio of 5/12. Training used the Adam optimizer~\cite{ref:Adam} with $\beta_1=\V{adam-b1}$ and $\beta_2=\V{adam-b2}$, and the learning rate followed a per-epoch cosine annealing schedule starting from \V{lr0}:
\begin{equation}
	\mathrm{lr}(t)=\mathrm{lr}_{\min}+\frac{1}{2}\left(\mathrm{lr}_0-\mathrm{lr}_{\min}\right)\left(1+\cos\frac{\pi t}{T}\right),
	\label{eq:cosine_lr}
\end{equation}
where $t$ is the current epoch, $T$ is the total number of epochs (\V{epochs}), and $\mathrm{lr}_{\min}$ is \V{lr-min}. The batch size was \V{batch}, with \V{steps-per-epoch} steps per epoch. During training, the SNR of each image was drawn independently from the uniform distribution on $[\V{snr-train-lo},\V{snr-train-hi}]$~dB, each image was flipped horizontally at random with probability \V{flip-p}, and the loss function was the MSE. To suppress gradient spikes from occasional batches, the gradient norm was clipped at a threshold of \V{clip} for all methods. Each method was trained for \V{epochs}~epochs, and the model from the epoch with the lowest validation MSE was used as the final model.

The directional-noise variance $\sigma_v^2$ of the proposed method depends on the modulation order: \V{sv2-m2} for BPSK, \V{sv2-m4} for QPSK, \V{sv2-m16} for 16QAM, and \V{sv2-m64} for 64QAM. These values were determined by a sweep: \numword{\V{sweep-npts}} candidates were compared for each modulation, and the one with the highest average peak signal-to-noise ratio (PSNR) on the official CIFAR-10 test set was selected (Section~\ref{app:sigma} of the Supplementary Material).

\begin{figure*}[!t]
	\centering
	\includegraphics{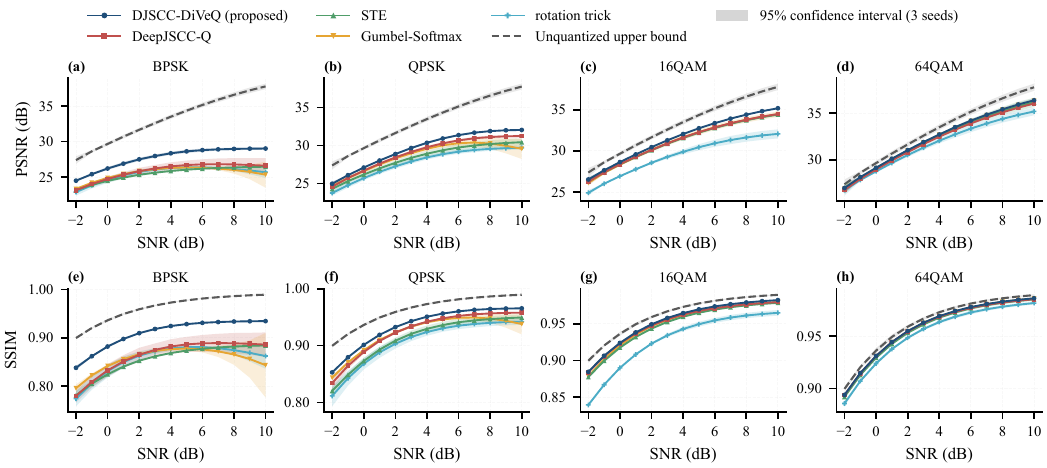}
	\caption{PSNR (top) and SSIM (bottom) of the five quantization methods and the unquantized upper bound over the AWGN channel (\V{n-test} test images; mean and 95\% confidence interval (CI) over \numword{\V{n-seeds}} random seeds).}
	\label{fig:main}
\end{figure*}

\subsubsection{Benchmarks}
Unless otherwise stated, all learned methods use the same encoder and decoder architectures, training settings, and random seeds, and they differ only in how the channel input is discretized.
\begin{itemize}
	\item \textbf{Unquantized upper bound}: The power-normalized encoder output is transmitted directly as continuous complex symbols without quantization. Constellation points that satisfy the same power constraint are a special case of continuous-valued channel inputs; hence, the optimal performance of a system with continuous-valued inputs is no lower than that of a constellation-constrained system. We estimate this upper bound with a model that has the same architecture and training protocol and uses continuous-valued channel inputs, and we refer to it as the unquantized upper bound.
	\item \textbf{Quantization methods}: The proposed quantizer is replaced with the soft-to-hard quantizer of DeepJSCC-Q~\cite{ref:DeepJSCCQ} in \eqref{eq:intro_softq},\footnote{DeepJSCC-Q retains the KL regularization term of the original paper (weight $\lambda=\V{q-lambda}$). Following the linear schedule of the original paper, the hardness parameter $\sigma_q$ starts at \V{q-sigma-start} and increases by \V{q-sigma-step} every \V{q-sigma-period} steps until it reaches \V{q-sigma-max}, and it is set to \V{q-sigma-eval} at inference. The original paper uses Adam ($\beta_2=0.99$), a learning rate of $10^{-4}$, and a batch size of 32, trains for at most 1000 epochs with early stopping on the validation loss, and increases $\sigma_q$ every 10,000 steps. Here, the optimizer, learning rate, batch size, and number of epochs follow Table~\ref{tab:exp_setting}, and the interval between increases is rescaled to \V{q-sigma-period} steps according to the batch size.} STE~\cite{ref:STE}, Gumbel-Softmax~\cite{ref:Gumbel}, or the rotation trick~\cite{ref:RotTrick}, with everything else unchanged.\footnote{STE, Gumbel-Softmax, and the rotation trick are used without the auxiliary losses of their original papers, and the logits of Gumbel-Softmax are computed from the distances to the constellation points to suit the fixed constellation. The formulations and parameters of all methods are given in Section~\ref{app:baselines} of the Supplementary Material.}
	\item \textbf{BPG + 5G NR LDPC}: This is a conventional separation-based scheme. Images are compressed with BPG~\cite{ref:BPG}, and the bitstream is encoded with the 5G NR LDPC code of 3GPP TS~38.212~\cite{ref:NRLDPC} and then modulated. The bitstream of each image is encoded into a single LDPC codeword that occupies \V{k-sym} complex symbols after modulation, the same as for the learned methods. The BPG quality is the highest for which the bitstream fits into the information bits of this codeword. The code rates are 1/3 and 1/2 for BPSK; 1/3, 1/2, and 2/3 for QPSK; and 1/5, 1/4, 1/3, 1/2, and 2/3 for 16QAM and 64QAM. At each SNR, the best PSNR and the best structural similarity (SSIM) over the code rates of the same modulation are selected separately, and the resulting envelope is used for comparison. When a frame fails to decode, the image is reconstructed from its per-channel mean. Implementation details are given in Section~\ref{app:baselines} of the Supplementary Material.
\end{itemize}

\subsubsection{Evaluation Metrics}
We evaluate the reconstruction quality in terms of PSNR (with pixel values normalized to $[0,1]$) and SSIM~\cite{ref:SSIM}. The test SNRs are the \V{n-snr-test} integer values from \V{snr-test-lo} to \V{snr-test-hi}~dB, and the ``13-point average'' below refers to the average over these SNRs. For each configuration, we report the mean over \numword{\V{n-seeds}} random seeds. Differences between methods are computed as seed-paired differences, and their 95\% confidence intervals (CIs) are computed from the $t$-distribution (\numword{\V{n-seeds}} seeds, two degrees of freedom).

\subsection{Comparison With Quantization Methods}
\label{subsec:quantizers}
Fig.~\ref{fig:main} plots the PSNR and SSIM of all methods versus the SNR for the four modulations. Table~\ref{tab:main} lists the 13-point averages, and Table~\ref{tab:diff} lists the seed-paired differences between the proposed method and each of the other methods. For all four modulations and at all \V{n-snr-test} SNRs, the mean PSNR of DJSCC-DiVeQ is higher than those of DeepJSCC-Q, STE, Gumbel-Softmax, and the rotation trick. The differences in the 13-point average PSNR are \V{dall-m2-min}--\V{dall-m2-max}~dB for BPSK, \V{dall-m4-min}--\V{dall-m4-max}~dB for QPSK, and \V{dall-m16-min}--\V{dall-m16-max}~dB for 16QAM. For 64QAM, the proposed method outperforms DeepJSCC-Q and the rotation trick by \V{dpsnr-m64} and \V{dq-rot-m64}~dB, respectively, and outperforms STE and Gumbel-Softmax by only \V{dq-ste-m64} and \V{dq-gb-m64}~dB, respectively. The SSIM results agree with the PSNR results, and with 64QAM the SSIMs of all methods are very close to one another.

\input{generated/tab_main}

\input{generated/tab_diff}

The quantization loss of every method, defined as the difference in the 13-point average PSNR between the unquantized upper bound and that method, decreases as the modulation order increases. For the proposed method, it decreases from \V{qloss-m2}~dB for BPSK to \V{qloss-m4}~dB for QPSK, \V{qloss-m16}~dB for 16QAM, and \V{qloss-m64}~dB for 64QAM (Table~\ref{tab:diff}). A denser constellation brings the channel input closer to continuous values, so the differences between quantization methods matter less for the reconstruction quality. Accordingly, the gains of the proposed method over DeepJSCC-Q, STE, and Gumbel-Softmax all decrease as the modulation order increases.

Fig.~\ref{fig:main} also shows that the curves of the digital schemes gradually flatten at high SNRs. From 8 to 10~dB, the PSNR of the proposed method increases by only \V{inc-dv-m2-8to10} and \V{inc-dv-m4-8to10}~dB with BPSK and QPSK, respectively, whereas that of the unquantized upper bound increases by \V{inc-an-8to10}~dB. When the channel noise is sufficiently small, the reconstruction quality is limited mainly by the resolution of the finite constellation, and the higher the modulation order, the higher the SNR at which this limit sets in.

\begin{figure}[!t]
	\centering
	\includegraphics{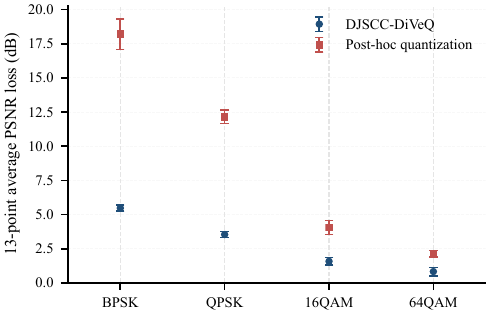}
	\caption{Quantization loss of the proposed method and of post-hoc quantization for the four modulations, i.e., the 13-point average PSNR of the unquantized upper bound minus that of the corresponding method (mean and 95\% CI over \numword{\V{n-seeds}} random seeds).}
	\label{fig:qloss}
\end{figure}

The cost of quantizing without quantization-aware training can be measured by post-hoc quantization. We take the model of the unquantized upper bound and, at test time, quantize its channel inputs directly to the nearest constellation points; as with the other methods, the receiver feeds the noisy symbols directly to the decoder. Fig.~\ref{fig:qloss} compares the loss of post-hoc quantization with the quantization loss of the proposed method, where each point is the 13-point average PSNR of the unquantized upper bound minus that of the corresponding method. The loss of post-hoc quantization is \V{c7loss-m2}, \V{c7loss-m4}, \V{c7loss-m16}, and \V{c7loss-m64}~dB for BPSK, QPSK, 16QAM, and 64QAM, respectively, whereas the quantization loss of the proposed method is \V{qloss-m2}, \V{qloss-m4}, \V{qloss-m16}, and \V{qloss-m64}~dB. Both decrease as the modulation order increases. The loss of post-hoc quantization is particularly large for low-order modulations such as BPSK and QPSK, which shows that including quantization in training is especially important for low-order modulations.

In summary, the proposed method achieves higher average reconstruction quality than DeepJSCC-Q, STE, Gumbel-Softmax, and the rotation trick for all four modulations, and its gains over the first three decrease as the modulation order increases. At the same time, its gap to the unquantized upper bound narrows from \V{qloss-m2}~dB to \V{qloss-m64}~dB as the modulation order increases.

\subsection{Backward Path Under the Selected \texorpdfstring{$\sigma_v^2$}{σv²}}
\label{subsec:verify}
\begin{figure}[!t]
	\centering
	\includegraphics{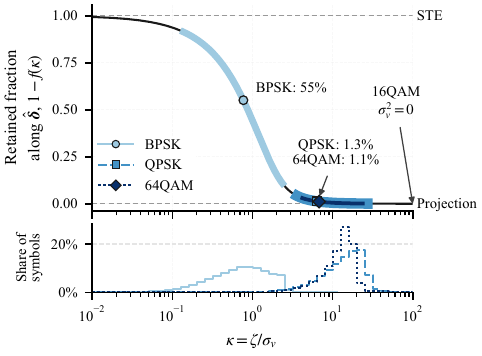}
	\caption{Operating points of the backward path for each modulation under the selected $\sigma_v^2$ (test set; \numword{\V{n-seeds}} random seeds pooled). Thick lines mark the $\kappa$ interval that contains more than 90\% of the symbols, and markers denote the mean of $1-f(\kappa)$. The bottom panel shows the distribution of $\kappa$ (10 logarithmically spaced bins per decade; the vertical axis is the fraction of symbols in each bin).}
	\label{fig:fkappa}
\end{figure}

We first check \eqref{eq:diveq_jac} and \eqref{eq:EJ} on the trained models. The check is needed because the original DiVeQ paper~\cite{ref:DiVeQ} writes the gradient in its Eq.~(10) with the noise-free direction, whereas both its forward pass (Eq.~(8) therein) and the implementation in this work use the noisy direction. The Jacobian of the quantizer, computed symbol by symbol with automatic differentiation, agrees with \eqref{eq:diveq_jac} and \eqref{eq:EJ} (Section~\ref{app:extra} of the Supplementary Material).

Fig.~\ref{fig:fkappa} shows the operating points of the backward path for each modulation under the selected $\sigma_v^2$. These points are computed from the $\kappa$ of each symbol in the trained models. With BPSK, the backward pass lies between the STE and the projection, retaining on average about \V{c6-keep-m2} of the gradient along $\hat{\boldsymbol{\delta}}$. With QPSK and 64QAM, it retains only about \V{c6-keep-hi} and is thus nearly the projection. Because $\sigma_v^2=0$ for 16QAM, the backward pass is exactly the projection. Hence, with 16QAM, the proposed method and the STE both use the hard decision in the training-time forward pass and differ only in the backward pass: the former removes $\mathbf{g}_{\parallel}$, whereas the latter passes it back unchanged. The \V{dq-ste-m16}~dB gap between them with 16QAM (Table~\ref{tab:diff}) stems from this difference. With QPSK and 64QAM, the directional noise is small relative to the quantization error, and the proposed method and the STE again differ mainly in the backward pass. With BPSK, by contrast, both the training-time forward and backward passes differ from those of the STE.

\begin{figure}[!t]
	\centering
	\includegraphics{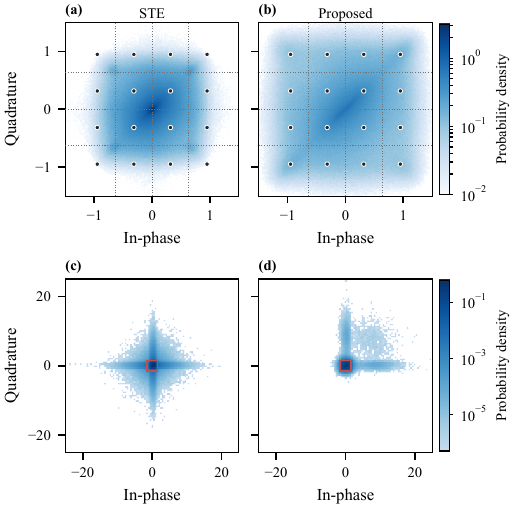}
	\caption{Distribution of the encoder outputs in the IQ plane with 16QAM: (a), (c) STE; (b), (d) proposed method. Panels (c) and (d) show all outputs, and the red squares mark the range shown in (a) and (b).}
	\label{fig:iq}
\end{figure}

BPSK uses only the I axis, and the trained encoder puts almost no power into the Q component: $(u^{(Q)})^2$ accounts for only \V{c6-bq-share-pct-min}--\V{c6-bq-share-pct-max} of $\zeta^2$ (Section~\ref{app:extra} of the Supplementary Material). Consequently, $\hat{\boldsymbol{\delta}}$ lies mostly along the I axis, and the projection mainly removes the gradient of the I component. Since the BPSK decision depends only on the I component, the projection removes most of the gradient that moves $\mathbf{u}$ across the decision boundary, and the remaining $\mathbf{g}_{\perp}$ lies mostly along the Q axis, which does not affect the decision. For a fixed upstream gradient, the backward pass with $\sigma_v^2=0$ passes only \V{c6-bq-sli0-pct-min}--\V{c6-bq-sli0-pct-max} of the I-component gradient back to the encoder, whereas the selected $\sigma_v^2=\V{sv2-m2}$ raises this fraction to \V{c6-bq-slif-pct-min}--\V{c6-bq-slif-pct-max}. Unlike the two-dimensional constellations, BPSK therefore relies on the directional noise to retain part of $\mathbf{g}_{\parallel}$.

\subsection{Distribution of the Encoder Outputs}
\label{subsec:iq}
Fig.~\ref{fig:iq} compares the encoder outputs of the STE and the proposed method with 16QAM, for which the two methods differ only in the backward pass. Consistent with the analysis in Section~\ref{subsec:backward}, some encoder outputs of the STE drift far outside the constellation (Fig.~\ref{fig:iq}(c)). On the test set, only \V{iq-far-ste} of the outputs have a component beyond $\pm2$, but they carry \V{iq-farpow-ste} of the power. Since \eqref{eq:enc_norm} fixes the power of each image, the other outputs contract toward the center of the constellation and concentrate around the origin, where four decision regions meet (Fig.~\ref{fig:iq}(a)). The encoder outputs of the STE also lie closer to the decision boundaries. With $d_{\min}$ denoting the minimum distance between constellation points, \V{bm-frac-ste} of them lie within $0.1d_{\min}/2$ of a decision boundary, compared with \V{bm-frac-dv} for the proposed method and \V{bm-frac-an} for the unquantized upper bound (Section~\ref{app:extra} of the Supplementary Material).

The projection in the proposed method removes the outward push: the outputs spread over all decision regions (Fig.~\ref{fig:iq}(b)), and only \V{iq-far-dv} of them lie beyond $\pm2$, with \V{iq-farpow-dv} of the power. The outputs in Fig.~\ref{fig:iq}(d) extend only in the positive direction because, in each model, more than \V{iq-far4-ch} of the outputs beyond $\pm4$ come from a single encoder output channel, whose large values are almost all positive.

\subsection{Comparison With the Separation-Based Scheme}
\label{subsec:sep}
\begin{figure}[!t]
	\centering
	\includegraphics{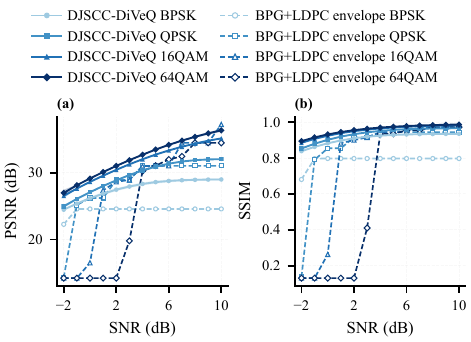}
	\caption{PSNR (a) and SSIM (b) of the proposed method and the same-modulation BPG + 5G NR LDPC envelope over the AWGN channel (\V{n-test} test images; for the proposed method, mean and 95\% CI over \numword{\V{n-seeds}} random seeds).}
	\label{fig:sep}
\end{figure}

Fig.~\ref{fig:sep} compares the PSNR and SSIM of the proposed method with those of the same-modulation envelope of the separation-based scheme. Below the decoding threshold, all frames of the separation-based scheme fail to decode, and the reconstruction degrades to the mean image; once the threshold is crossed, the PSNR quickly rises to a plateau determined by the BPG bitstream. The reconstruction quality of the proposed method, by contrast, varies smoothly with the SNR, and its 13-point average PSNR exceeds that of the same-modulation envelope by \V{sep-dv-m4}--\V{extsep-dv-m64}~dB. The envelope exceeds the proposed method only at \V{envwin-m4-snrs}~dB with QPSK and at \V{envwin-m16-snrs}~dB with 16QAM.

\begin{figure}[!t]
	\centering
	\includegraphics{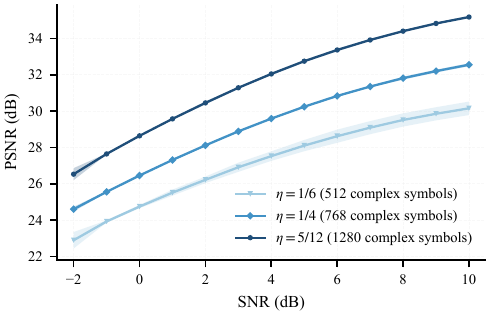}
	\caption{PSNR of the proposed method with 16QAM at three bandwidth compression ratios (\V{n-test} test images; mean and 95\% CI over \numword{\V{n-seeds}} random seeds).}
	\label{fig:ratio}
\end{figure}

\begin{figure}[!t]
	\centering
	\includegraphics{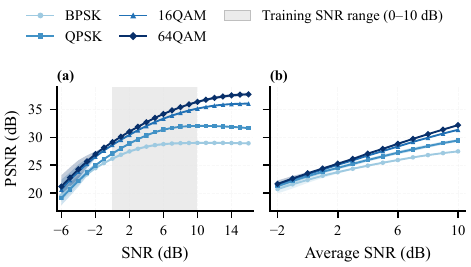}
	\caption{PSNR of the proposed method over the AWGN channel outside the training SNR range (a) and over the Rayleigh block-fading channel (b) (\V{n-test} test images; mean and 95\% CI over \numword{\V{n-seeds}} random seeds).}
	\label{fig:robust}
\end{figure}

\begin{figure*}[!t]
	\centering
	\includegraphics{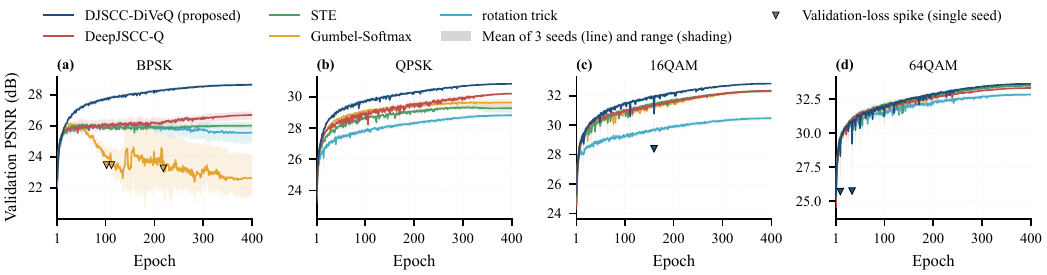}
	\caption{Validation PSNR of the five quantization methods during training (\V{n-val} validation images).}
	\label{fig:conv}
\end{figure*}

\subsection{Performance Under Different Compression Ratios and Channel Conditions}
\label{subsec:robust}
Fig.~\ref{fig:ratio} shows the PSNR of the proposed method with 16QAM at three bandwidth compression ratios. The number of encoder output channels is set to \V{c-cr6}, \V{c-cr4}, and \V{c-out}, corresponding to compression ratios of 1/6, 1/4, and 5/12, respectively, with all other settings unchanged. The 13-point average PSNRs are \V{psnr-cr6}, \V{psnr-cr4}, and \V{psnr-cr512}~dB, respectively, and at every SNR the PSNR increases with the compression ratio.

Without retraining the models, we extended the test SNR range of the AWGN channel to cover \V{oob-snr-lo} to \V{oob-snr-hi}~dB; Fig.~\ref{fig:robust}(a) shows the resulting PSNR of the proposed method. Below the training SNR range, the PSNR decreases smoothly as the SNR decreases, by \V{oob5k-slope-min}--\V{oob5k-slope-max}~dB for every 1~dB decrease in SNR. Above the training SNR range, the curves for 16QAM and 64QAM keep rising up to \V{oob-snr-hi}~dB with diminishing increments. Those for BPSK and QPSK peak at \V{oob5k-peak-snr}~dB and are \V{oob5k-drop-m2} and \V{oob5k-drop-m4}~dB lower, respectively, at \V{oob-snr-hi}~dB.

Fig.~\ref{fig:robust}(b) shows the results over a Rayleigh block-fading channel. Each image experiences an independent complex Gaussian fading coefficient, the receiver has perfect channel state information and performs zero-forcing equalization, and the SNR input to the encoder and decoder is the average SNR. The PSNR increases monotonically with the average SNR and is lower at every point than that of the same model over the AWGN channel. The 13-point average PSNRs are \V{ray-dv-m2}, \V{ray-dv-m4}, \V{ray-dv-m16}, and \V{ray-dv-m64}~dB for BPSK, QPSK, 16QAM, and 64QAM, respectively. These values are \V{ray-gap-min}--\V{ray-gap-max}~dB lower than those over the AWGN channel, and the gap grows with the modulation order.

\subsection{Further Analysis}
\label{subsec:analysis}

\subsubsection{Training Convergence}
Fig.~\ref{fig:conv} shows the validation PSNR of the five quantization methods during training, where the SNRs of each validation batch form an evenly spaced grid on $[\V{snr-train-lo},\V{snr-train-hi}]$~dB. Averaged over the \numword{\V{n-seeds}} seeds, all curves except the BPSK curves of STE, Gumbel-Softmax, and the rotation trick reach 95\% of their total gain (the difference between epochs \V{epochs} and 1) between epochs \V{conv-t95-allq-min} and \V{conv-t95-allq-max}. These methods thus converge at similar speeds. At the end of training, the spread across seeds for the proposed method is at most \V{conv-r400-dv-max}~dB for all four modulations. With BPSK, the mean curves of STE, Gumbel-Softmax, and the rotation trick already peak at epochs \V{conv-peak-ste-m2}, \V{conv-peak-gb-m2}, and \V{conv-peak-rot-m2}, respectively. The curve of Gumbel-Softmax then falls with large fluctuations; at epoch \V{epochs}, it is \V{conv-gb-m2-drop}~dB below its peak, with a spread of \V{conv-gb-m2-r400}~dB across seeds.

During training, the proposed method experienced \numword{\V{conv-njump}} validation-loss spikes, in each of which the validation loss exceeded \numtimes{\V{conv-jump-thr}} its previous minimum (epoch \V{conv-jump-m16} with 16QAM and epochs \V{conv-jump-m64} with 64QAM). Each spike lasted only one epoch, and the validation PSNR in the next epoch differed by at most \V{conv-jump-dmax}~dB from that in the epoch before the spike. Among the other methods, only Gumbel-Softmax with BPSK exhibited such spikes, in two of its \numword{\V{n-seeds}} seeds. From the first spike onward, the validation loss in both seeds exceeded \numtimes{\V{conv-jump-thr}} its previous minimum in most epochs, including epoch~\V{epochs}.

\subsubsection{Constellation-Point Usage and PAPR}
\begin{figure}[!t]
	\centering
	\includegraphics{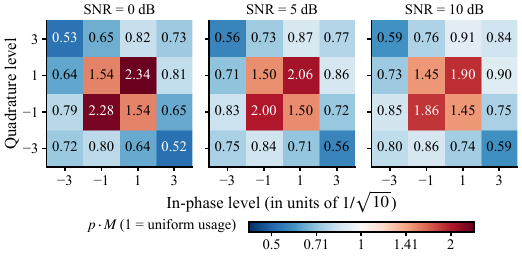}
	\caption{Constellation-point usage probabilities of the proposed method with 16QAM (all symbols of the \V{n-test} test images; mean over \numword{\V{n-seeds}} random seeds; expressed as $p\cdot M$, where 1 corresponds to uniform usage; logarithmic color scale).}
	\label{fig:pmf}
\end{figure}

We counted how often the symbols of the entire test set fell on each constellation point. Fig.~\ref{fig:pmf} shows the constellation-point usage probabilities of the proposed method with 16QAM at 0, 5, and 10~dB, expressed as $p\cdot M$ so that 1 corresponds to uniform usage. The proposed method favors the low-energy inner ring. The total probability of the four inner points is \V{c3-inner-s0}, \V{c3-inner-s5}, and \V{c3-inner-s10} at 0, 5, and 10~dB, respectively, compared with \V{c3-unif-ring} under uniform usage, whereas the four outer corner points together account for only \V{c3-outer-min}--\V{c3-outer-max}. Because the proposed method uses no auxiliary loss, this usage distribution emerges naturally during training.

The usage distribution of the proposed method is close to the Maxwell--Boltzmann distribution $p_m\propto e^{-\nu\|\mathbf{c}_m\|_2^2}$ with the same average energy: their entropies differ by only \V{c3-mbgap-m16-min}--\V{c3-mbgap-m16-max}~bit (\V{c3-mbgap-m64-min}--\V{c3-mbgap-m64-max}~bit for 64QAM). This is exactly the family of distributions used for probabilistic shaping over the AWGN channel~\cite{ref:Stark,ref:Aoudia}. Using the constellation points uniformly costs up to 1.53~dB in power efficiency relative to a Gaussian input. Selecting the points according to a Maxwell--Boltzmann distribution recovers part of this loss (the shaping gain)~\cite{ref:Bocherer}. Without any explicit constraint, the distribution that the proposed method learns during training is close to this family of distributions; a similar observation was reported for JCM~\cite{ref:JCM}.

The price of this usage distribution is a higher PAPR. We compute the PAPR as the ratio of the peak power to the average power of the complex symbols transmitted for each image. With 16QAM and 64QAM, the mean PAPR of the proposed method is \V{papr-dv-m16} and \V{papr-dv-m64}~dB, respectively, compared with \V{papr-unif-m16} and \V{papr-unif-m64}~dB under uniform usage. Because the inner points are used more often, the average power is lower; after the per-image power normalization, the peaks of the outer points are therefore relatively higher. The constellation points of BPSK and QPSK all have the same energy, so their PAPR is 0~dB. For reference, the mean PAPR of the unquantized upper bound is \V{papr-an}~dB. With 16QAM and 64QAM, the PAPR of the proposed method is higher than those of DeepJSCC-Q and Gumbel-Softmax and lower than those of STE and the rotation trick (Section~\ref{app:extra} of the Supplementary Material).

\subsubsection{Reconstruction Examples}
\begin{figure}[!t]
	\centering
	\includegraphics{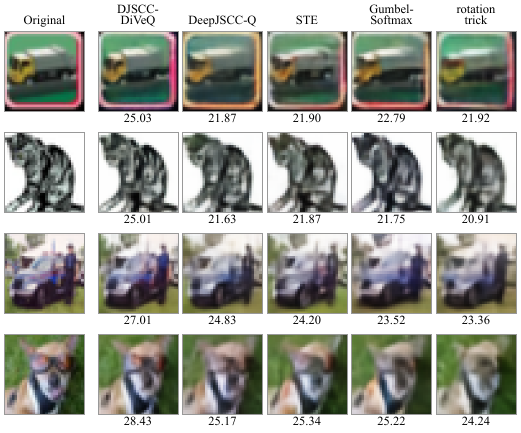}
	\caption{Reconstruction examples of the five quantization methods with BPSK at 10~dB over the AWGN channel. The number below each image is its PSNR in dB.}
	\label{fig:recon}
\end{figure}

Fig.~\ref{fig:recon} shows reconstruction examples of the five quantization methods with BPSK at 10~dB. Over all test images, the proposed method achieves the highest PSNR on at least \V{recon-all-best-pct}\% of the images, with a median margin of at least \V{recon-all-gain-med}~dB over the second-best method.

\section{Conclusion}
\label{sec:conclusion}
This paper proposes DJSCC-DiVeQ, which uses DiVeQ to realize a trainable nearest-neighbor hard decision on standard BPSK and QAM constellations. The transmitter outputs standard constellation points and adjusts only the overall amplitude per image, which makes it compatible with existing digital modulators. During training, the quantizer output is written as the sum of the input and the quantization error, and the gradient flows back to the encoder according to the geometry of the quantization error. No soft approximation, probabilistic sampling of constellation points, or auxiliary loss is needed. We derive the expectation of the surrogate Jacobian over the directional noise. It shows that the gradient component along the direction of the quantization error is removed entirely when the noise variance is zero and is increasingly retained as the variance grows, so that the backward pass approaches the STE. We verify this result by automatic differentiation on trained models and report the operating points of the backward path for each modulation under the selected parameters.

In AWGN-channel experiments with training on CIFAR-10 and testing on CIFAR-10.1, the proposed method achieves higher average reconstruction quality than DeepJSCC-Q, STE, Gumbel-Softmax, and the rotation trick for all four modulations. Its gains over the first three decrease as the modulation order increases. With 16QAM, the proposed method and the STE share the same training-time forward pass and differ only in the backward pass. The proposed method removes the gradient component along the quantization error, and its update therefore does not keep pushing the encoder output toward the decision boundary. The gap between them shows that, on a fixed constellation, how the gradient passes through the quantizer has a practical effect on the reconstruction quality. The 13-point average PSNR of the proposed method also exceeds that of the separation-based scheme composed of BPG and 5G NR LDPC codes. The reconstruction quality of the proposed method varies smoothly with the SNR, without a cliff effect. Without any auxiliary loss, the proposed method favors the low-energy inner constellation points, with a usage distribution close to a Maxwell--Boltzmann distribution, at the cost of a higher PAPR. The proposed method also converges at a speed similar to that of the other methods.

Future work may include the following directions. The proposed method could be trained and evaluated over fading channels or in OFDM systems and compared with joint coding-modulation methods such as JCM~\cite{ref:JCM} and MDJCM~\cite{ref:MDJCM}. The directional-noise variance $\sigma_v^2$ could be selected adaptively, and the effect of the directional noise on performance could be examined separately. The proposed method could also be combined with rate adaptation or retransmission mechanisms. Finally, the fixed codebook could be made trainable and learned with the gradient that DiVeQ provides for the codewords~\cite{ref:DiVeQ}.

\IEEEtriggeratref{17}

\clearpage
\twocolumn[{\centering{\LARGE Supplementary Material}\par\vspace{3ex}}]
\setcounter{section}{0}
\setcounter{subsection}{0}
\setcounter{figure}{0}
\setcounter{table}{0}
\setcounter{equation}{0}
\renewcommand{\thesection}{S\arabic{section}}
\renewcommand{\thesubsection}{\thesection-\Alph{subsection}}
\renewcommand{\thefigure}{S\arabic{figure}}
\renewcommand{\thetable}{S\arabic{table}}
\renewcommand{\theequation}{S\arabic{equation}}
\def\theHsection{S\arabic{section}}
\def\theHsubsection{\theHsection-\Alph{subsection}}
\def\theHfigure{S\arabic{figure}}
\def\theHtable{S\arabic{table}}
\def\theHequation{S\arabic{equation}}

This Supplementary Material provides the proof of Proposition~\ref{prop:EJ} of the main text (Section~\ref{app:proof}), the selection of the directional-noise variance $\sigma_v^2$ (Section~\ref{app:sigma}), the implementation details of the benchmarks (Section~\ref{app:baselines}), and additional results (Section~\ref{app:extra}). Section, equation, figure, and table numbers without the prefix S refer to the main text, and references are numbered according to the reference list of the main text.

\section{Proof of Proposition~\ref{prop:EJ}}
\label{app:proof}
\textbf{Surrogate Jacobian.} In the interior of the decision region containing $\mathbf{u}$, $\mathbf{c}^\star$ is constant in a neighborhood of $\mathbf{u}$, so $\partial\boldsymbol{\delta}/\partial\mathbf{u}=-\mathbf{I}_2$, and for $\zeta>0$, $\partial\zeta/\partial\mathbf{u}=\hat{\boldsymbol{\delta}}^{\top}\partial\boldsymbol{\delta}/\partial\mathbf{u}=-\hat{\boldsymbol{\delta}}^{\top}$. Because of the stop-gradient, $\mathbf{a}$ is treated as a constant in the backward pass. By \eqref{eq:diveq_forward}, $\mathbf{J}=\mathbf{I}_2+\mathbf{a}\,\partial\zeta/\partial\mathbf{u}=\mathbf{I}_2-\mathbf{a}\hat{\boldsymbol{\delta}}^{\top}$, which is \eqref{eq:diveq_jac}.

\textbf{Expectation.} Since $\mathbf{J}$ is linear in $\mathbf{a}$, $\mathbb{E}[\mathbf{J}]=\mathbf{I}_2-\mathbb{E}[\mathbf{a}]\hat{\boldsymbol{\delta}}^{\top}$. Let $\mathbf{Q}$ be an orthogonal matrix that maps $\hat{\boldsymbol{\delta}}$ to $\mathbf{e}_1=(1,0)^{\top}$, and let $\mathbf{X}=\mathbf{Q}(\boldsymbol{\delta}+\mathbf{v})/\sigma_v$. Because the distribution of $\mathbf{v}$ is isotropic, $\mathbf{X}\sim\mathcal{N}(\kappa\mathbf{e}_1,\mathbf{I}_2)$; neglecting $\varepsilon$, we have $\mathbf{Q}\mathbf{a}=\mathbf{X}/\|\mathbf{X}\|_2$ (where $\mathbf{X}\neq\mathbf{0}$ holds almost surely). Replacing $X_2$ with $-X_2$ leaves the distribution of $\mathbf{X}$ unchanged but flips the sign of $X_2/\|\mathbf{X}\|_2$, so $\mathbb{E}[X_2/\|\mathbf{X}\|_2]=0$. Define
\begin{equation}
	f(\kappa)=\mathbb{E}\!\left[\frac{X_1}{\|\mathbf{X}\|_2}\right],
	\label{eq:f_def}
\end{equation}
so that $\mathbb{E}[\mathbf{Q}\mathbf{a}]=f(\kappa)\mathbf{e}_1$ and $\mathbb{E}[\mathbf{a}]=f(\kappa)\mathbf{Q}^{\top}\mathbf{e}_1=f(\kappa)\hat{\boldsymbol{\delta}}$. Substituting this result yields \eqref{eq:EJ}.

\textbf{Closed form.} We have $X_1/\|\mathbf{X}\|_2=\cos\psi$, where $\psi$ is the angle between $\mathbf{X}$ and $\mathbf{e}_1$. Since $\mathbf{X}$ is a two-dimensional normal vector with mean $\kappa\mathbf{e}_1$ and identity covariance, $f(\kappa)$ is the expectation $\mathbb{E}[\cos\psi]$ under the ``displaced normal'' angular distribution $DN(\gamma)$ of Kendall~\cite{ref:Kendall} with $\gamma=\kappa$. In other words, this quantity is the mean resultant length of the two-dimensional projected normal distribution. The last expression in Eq.~(3) on p.~370 of Kendall~\cite{ref:Kendall}, together with Eq.~(4) there, gives its closed form, which is \eqref{eq:fkappa}; Wang and Gelfand~\cite{ref:Wang} quote the same result for the identity-covariance case on p.~116.

\textbf{Monotonicity and limits.} To establish these properties, we use the identity $r^{-1}=\pi^{-1/2}\int_0^{\infty}t^{-1/2}e^{-tr^2}\,\mathrm{d}t$, valid for $r>0$, together with the identities
\begin{gather*}
	\mathbb{E}\big[X_1e^{-tX_1^2}\big]=\frac{\kappa}{(1+2t)^{3/2}}\exp\!\Big(-\frac{\kappa^2t}{1+2t}\Big),\\
	\mathbb{E}\big[e^{-tX_2^2}\big]=\frac{1}{(1+2t)^{1/2}},
\end{gather*}
which hold for independent $X_1\sim\mathcal{N}(\kappa,1)$ and $X_2\sim\mathcal{N}(0,1)$. Exchanging the order of expectation and integration (the integrand is absolutely integrable) gives
\begin{equation*}
	f(\kappa)=\frac{\kappa}{\sqrt{\pi}}\int_0^{\infty}\frac{t^{-1/2}}{(1+2t)^{2}}\exp\!\Big(-\frac{\kappa^2t}{1+2t}\Big)\mathrm{d}t .
\end{equation*}
The substitution $s=2\kappa^2t/(1+2t)$ then yields
\begin{equation}
	f(\kappa)=\frac{1}{\sqrt{2\pi}}\int_0^{\kappa^2}s^{-1/2}\Big(1-\frac{s}{\kappa^2}\Big)^{1/2}e^{-s/2}\,\mathrm{d}s .
	\label{eq:f_int}
\end{equation}
For each fixed $s$, the integrand increases strictly with $\kappa$, and so does the upper limit of integration; hence, $f$ is strictly increasing on $(0,\infty)$. By \eqref{eq:f_int}, $0<f(\kappa)\le(2\pi)^{-1/2}\int_0^{\kappa^2}s^{-1/2}\mathrm{d}s=\kappa\sqrt{2/\pi}$, so $f(\kappa)\to0$ as $\kappa\to0$; the closed form \eqref{eq:fkappa} further gives $f(\kappa)=\frac{1}{2}\sqrt{\pi/2}\,\kappa+O(\kappa^3)$. As $\kappa\to\infty$, the monotone convergence theorem gives $f(\kappa)\to(2\pi)^{-1/2}\int_0^{\infty}s^{-1/2}e^{-s/2}\,\mathrm{d}s=1$. Furthermore,
\begin{multline*}
	1-f(\kappa)=\frac{1}{\sqrt{2\pi}}\int_0^{\kappa^2}s^{-1/2}\Big(1-\big(1-\tfrac{s}{\kappa^2}\big)^{1/2}\Big)e^{-s/2}\,\mathrm{d}s\\
	+\frac{1}{\sqrt{2\pi}}\int_{\kappa^2}^{\infty}s^{-1/2}e^{-s/2}\,\mathrm{d}s .
\end{multline*}
The second term decays exponentially as $\kappa$ grows. For the first term, $1-\sqrt{1-x}\le x$ for $0\le x\le1$ and $\kappa^2\big(1-\sqrt{1-s/\kappa^2}\big)\to s/2$, so the dominated convergence theorem gives $\kappa^2(1-f(\kappa))\to\frac{1}{2\sqrt{2\pi}}\int_0^{\infty}s^{1/2}e^{-s/2}\,\mathrm{d}s=\frac{1}{2}$. That is, $1-f(\kappa)\sim1/(2\kappa^2)$ as $\kappa\to\infty$, which is consistent with the asymptote in Fig.~\ref{fig:jaccheck}(b).

\textbf{Forward deviation.} During training, $\mathbf{u}_q-\mathbf{c}^\star=\zeta(\mathbf{a}-\hat{\boldsymbol{\delta}})$. Neglecting $\varepsilon$, we have $\|\mathbf{a}\|_2=1$, and therefore
\begin{align*}
	\mathbb{E}\|\mathbf{u}_q-\mathbf{c}^\star\|_2^2&=\zeta^2\big(2-2\hat{\boldsymbol{\delta}}^{\top}\mathbb{E}[\mathbf{a}]\big)\\
	&=2\zeta^2\big(1-f(\kappa)\big)=\sigma_v^2\,h(\kappa),
\end{align*}
where $h(\kappa)=2\kappa^2(1-f(\kappa))$. This proves \eqref{eq:fwd_dev}. By the limiting behavior above, $h(\kappa)\to0$ as $\kappa\to0$ and $h(\kappa)\to1$ as $\kappa\to\infty$. Numerical evaluation shows that $h$ attains its maximum at $\kappa\approx\V{c6-gmax-k}$ and that this maximum does not exceed \V{c6-gmax}; hence, the mean squared deviation is at most $\V{c6-gmax}\,\sigma_v^2$.

\section{Selection of the Directional-Noise Variance}
\label{app:sigma}
The value of $\sigma_v^2$ for the proposed method was determined by a preliminary sweep. The sweep covered \numword{\V{sweep-npts}} values for each modulation, namely \V{sweep-grid-m2} for BPSK; \V{sweep-grid-m4} for QPSK; \V{sweep-grid-m16} for 16QAM; and \V{sweep-grid-m64} for 64QAM. For each value, a model was trained at least once with random seed \V{sweep-seed} for \V{sweep-epochs}~epochs per run. Unlike in Section~\ref{subsec:setup}, the gradient norm was not clipped, and the learning rate was multiplied by 0.8 after every seven consecutive epochs without a new minimum of the validation loss. The sweep used all \V{n-official-test} images of the official CIFAR-10 test set as the validation set (the validation set in Section~\ref{subsec:setup} is drawn from it). For each modulation, the value with the highest 13-point average PSNR on this set was selected; these are the values listed in Table~\ref{tab:exp_setting}. CIFAR-10.1, the test set used for reporting results, was not involved in this sweep.

\section{Implementation Details of the Benchmarks}
\label{app:baselines}

\subsection{Alternative Differentiable Quantizers}
All of the following methods operate on the two-dimensional vector $\mathbf{u}$ of each complex symbol and use the standard constellation of each modulation with unit average energy, and their forward outputs all lie on constellation points.
\begin{itemize}
	\item STE~\cite{ref:STE}: The forward pass takes the nearest constellation point, and the backward pass leaves the gradient unchanged, which amounts to setting the Jacobian to the identity matrix.
	\item Gumbel-Softmax~\cite{ref:Gumbel}: The logit of the $j$th constellation point is $-\sigma_q\|\mathbf{u}-\mathbf{c}_j\|_2^2$, where $\sigma_q$ follows the same schedule as in DeepJSCC-Q. During training, the forward pass draws a hard Gumbel-Max sample, and the backward pass uses the Gumbel-Softmax relaxation with temperature $\tau$, where $\tau=\max(\V{gb-tau-min},\,e^{-rt})$ is updated every \V{gb-interval} steps, $t$ is the training step, and $r$ is \V{gb-rate}. At inference, the nearest constellation point is taken. In the original paper, the logits are output directly by the network; here, distance-based logits are used instead to suit the fixed constellation, and we set their scale $\sigma_q$, as the original paper has no counterpart to it.
	\item Rotation trick~\cite{ref:RotTrick}: The forward pass takes the nearest constellation point $\mathbf{c}^\star$, and the backward pass propagates the gradient through the matrix $\rho\mathbf{T}$, where $\mathbf{T}$ rotates the direction of $\mathbf{u}$ to that of $\mathbf{c}^\star$ and $\rho=\|\mathbf{c}^\star\|_2/\max(\|\mathbf{u}\|_2,10^{-6})$; the same lower bound applies when $\mathbf{u}$ is normalized to form $\mathbf{T}$. Symbols near the origin make $\rho$ large. Under the common gradient-clipping threshold, the fractions of clipped batches in the last 50 epochs of training were \V{clip-rot-m2-min}--\V{clip-rot-m2-max}, \V{clip-rot-m4-min}--\V{clip-rot-m4-max}, \V{clip-rot-m16-min}--\V{clip-rot-m16-max}, and \V{clip-rot-m64-min}--\V{clip-rot-m64-max} with BPSK, QPSK, 16QAM, and 64QAM, respectively (ranges over \numword{\V{n-seeds}} random seeds). Among the other methods, these fractions were \V{clip-ste-m2-min}--\V{clip-ste-m2-max} for STE and \V{clip-gb-m2-min}--\V{clip-gb-m2-max} for Gumbel-Softmax with BPSK, and at most \V{clip-rest-max} in all other cases.
\end{itemize}
None of these methods uses the auxiliary losses of its original paper (e.g., the commitment loss of the rotation trick and the Kullback--Leibler (KL) term of Gumbel-Softmax in variational autoencoders), so that they differ only in how the quantizer is treated during training, that is, in its training-time forward pass and its gradient. The KL regularization term of DeepJSCC-Q is part of the method itself and is therefore retained.

\subsection{BPG + 5G NR LDPC}
The separation-based scheme processes each image independently. The image is first compressed with the x265 backend of libbpg~\V{sw-bpg}~\cite{ref:BPG} (options \V{bpg-args}) into the highest-quality bitstream that fits the budget, and the bitstream is then transmitted in a single LDPC codeword. With BPSK at a code rate of 1/3, the bitstreams of 13 of the \V{n-test} test images exceed the budget at every BPG quality; these images are treated as decoding failures. The LDPC codeword has $N\log_2 M$ coded bits, and the number of information bits is the product of the number of coded bits and the code rate, rounded down to an integer. The information bits that remain after the bitstream are filled with pseudorandom padding bits, which the decoder treats as ordinary information bits. Encoding and decoding use Sionna~\V{sw-sionna}~\cite{ref:Sionna}, with single-code-block encoding, rate matching, and bit interleaving according to 3GPP TS~38.212~\cite{ref:NRLDPC}. The receiver computes the bit log-likelihood ratios from the exact posterior probabilities and decodes with \V{ldpc-iters} iterations of sum-product belief propagation. The SNR definition and the generation of the channel noise are the same as for the learned methods, and each image is simulated with \V{mc-nreal} independent channel realizations at each SNR (one for the learned methods). To favor the separation-based scheme, we ignore the BPG file-header overhead, assume that the receiver knows the bitstream length, and, instead of adding a cyclic redundancy check, assume that the receiver can detect decoding errors. A frame decoding failure is declared whenever any information bit is decoded incorrectly, and the image is then reconstructed from its true per-channel mean. On the other hand, the short code length and the unexploited padding bits work against this scheme.

\section{Additional Results}
\label{app:extra}
\begin{figure}[!t]
	\centering
	\includegraphics{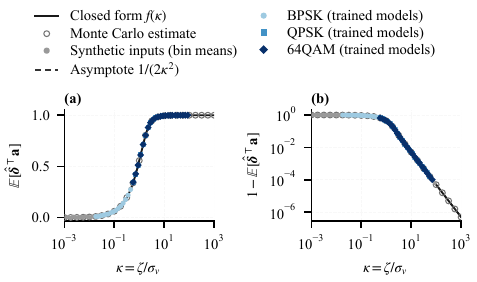}
	\caption{Check of the surrogate Jacobian of the DiVeQ quantizer: (a) $\mathbb{E}[\hat{\boldsymbol{\delta}}^{\top}\mathbf{a}]$ and $f(\kappa)$; (b) $1-\mathbb{E}[\hat{\boldsymbol{\delta}}^{\top}\mathbf{a}]$ on a logarithmic vertical axis. Monte Carlo estimates use \V{c6-mc-n} draws of $\mathbf{X}\sim\mathcal{N}(\kappa\mathbf{e}_1,\mathbf{I}_2)$ at each $\kappa$. For the trained models, the \numword{\V{n-seeds}} seeds are pooled, and the 95\% confidence intervals in (a) are smaller than the markers.}
	\label{fig:jaccheck}
\end{figure}

\textbf{Jacobian check.} For the \numword{\V{n-seeds}} trained models of each of the four modulations, we took the encoder outputs on the test set (with the SNR of each image drawn from $\mathcal{U}(\V{snr-train-lo},\V{snr-train-hi})$~dB), with \V{c6-nsym-model} symbols per model. We drew the directional noise \numtimes{\V{c6-ndraw}} per symbol and obtained the $2\times2$ Jacobian of each symbol from two vector-Jacobian products. Since the output of each symbol depends only on its own input, the analysis can be carried out symbol by symbol. The Jacobians obtained by automatic differentiation agree symbol by symbol with $\mathbf{I}_2-\mathbf{a}\hat{\boldsymbol{\delta}}^{\top}$ computed from \eqref{eq:diveq_jac} with the same draw of the directional noise, with differences of at most \V{c6-jac-dev}. For 16QAM, where $\sigma_v^2=0$, the Jacobian of every symbol is, neglecting $\varepsilon$, the projection $\mathbf{I}_2-\hat{\boldsymbol{\delta}}\hat{\boldsymbol{\delta}}^{\top}$. After binning by $\kappa$ (\V{c6-bins-per-decade} bins per decade), the \numword{\V{c6-nmodels-tested}} models of BPSK, QPSK, and 64QAM yield \V{c6-nbins} bins that contain at least \V{c6-minsym} symbols each. In all \V{c6-ncomp} comparisons, both the difference between the within-bin mean of $\hat{\boldsymbol{\delta}}^{\top}\mathbf{a}$ and $f(\kappa)$ and the mean of the component of $\mathbf{a}$ perpendicular to $\hat{\boldsymbol{\delta}}$ lie within \V{c6-zmax} standard errors. Fig.~\ref{fig:jaccheck} compares the mean of $\hat{\boldsymbol{\delta}}^{\top}\mathbf{a}$ with $f(\kappa)$. The same test on synthetic inputs with $\kappa$ ranging from \V{c6-syn-klo} to \V{c6-syn-khi} ($\sigma_v^2=\V{c6-syn-sv2}$) also shows agreement.

\textbf{Statistics of the BPSK encoder output.} The share of $(u^{(Q)})^2$ and the gradient pass-through fractions for BPSK in Section~\ref{subsec:verify} were computed with the models of the \numword{\V{n-seeds}} random seeds on a fixed set of \V{c6-bq-nimg} images from the official training set. The SNR was drawn from $\mathcal{U}(\V{snr-train-lo},\V{snr-train-hi})$~dB. With $g_n$ and $\tilde{g}_n$ denoting the I components of the upstream gradient and of the gradient passed back for the $n$th symbol, the pass-through fraction is $\sum_n\tilde{g}_ng_n/\sum_ng_n^2$ over all symbols, averaged over \numword{\V{c6-ndraw}} draws of the directional noise. Two sets of upstream gradients were used, one from a forward pass with $\sigma_v^2=0$ and the other from a forward pass with $\sigma_v^2=\V{sv2-m2}$. With each set held fixed, only $\sigma_v^2$ was changed in the backward pass; the reported ranges cover both sets and all seeds.

\textbf{Distance to the decision boundaries.} For the proposed method, the STE, and the unquantized upper bound with 16QAM (\numword{\V{n-seeds}} models each), we computed the distance from each encoder output on the test set to the nearest decision boundary, with the SNR of each image drawn from $\mathcal{U}(\V{snr-train-lo},\V{snr-train-hi})$~dB, in units of $d_{\min}/2$, half the minimum distance between constellation points. The fraction of distances below 0.1 is \V{bm-frac-ste-1d} for the STE (\V{bm-frac-ste-min}--\V{bm-frac-ste-max} over the seeds), \V{bm-frac-dv-1d} for the proposed method (\V{bm-frac-dv-min}--\V{bm-frac-dv-max}), and \V{bm-frac-an-1d} for the unquantized upper bound, compared with \V{bm-uniform} for outputs distributed uniformly in an inner decision region. The median distances are \V{bm-med-ste}, \V{bm-med-dv}, and \V{bm-med-an}, respectively. With the SNR fixed at 0, 5, or 10~dB, each fraction changes by less than one percentage point. The shares of the outputs with an I or Q component beyond $\pm2$ and of their power, reported in Section~\ref{subsec:iq}, were computed from the same encoder outputs with the SNRs drawn from $\mathcal{U}(\V{snr-train-lo},\V{snr-train-hi})$~dB.

\textbf{Peak-to-average power ratio (PAPR).} Table~\ref{tab:papr} lists the PAPR of the transmitted symbols of all methods with 16QAM and 64QAM. Since the constellation points of BPSK and QPSK all have the same energy, the PAPR of every quantization method is 0~dB with these two modulations.

\input{generated/tab_papr}

\begin{figure}[!t]
	\centering
	\includegraphics{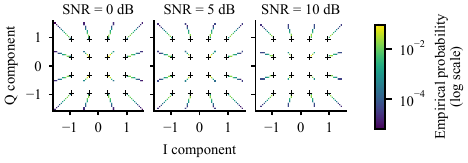}
	\caption{Transmitted-symbol density of the proposed method with 16QAM after the per-image power normalization (first random seed, \V{n-test} test images; plus signs mark the standard constellation points; logarithmic color scale).}
	\label{fig:txd16}
\end{figure}

\textbf{Transmitted symbols.} Fig.~\ref{fig:txd16} shows the transmitted-symbol density of the proposed method with 16QAM after the per-image power normalization. The per-image scaling stretches the symbols of each constellation point into a radial streak, along which the position is determined by the scaling factor $\alpha$ of the corresponding image. At SNRs of 0, 5, and 10~dB, the mean of $\alpha$ over the test images and the \numword{\V{n-seeds}} seeds is \V{c3-alpha-m16-min}--\V{c3-alpha-m16-max} with 16QAM and \V{c3-alpha-m64-min}--\V{c3-alpha-m64-max} with 64QAM; that is, images that use the inner points more often are scaled up as a whole.

\end{document}

%% file: generated/tab_setup.tex
\begin{table}[!t]
	\caption{Experimental Setup}
	\label{tab:exp_setting}
	\centering
	\footnotesize
	\renewcommand{\arraystretch}{1.15}
	\begin{tabular}{@{}p{0.30\columnwidth}p{0.64\columnwidth}@{}}
		\toprule
		Item & Setting \\
		\midrule
		Dataset & CIFAR-10 for training (\V{n-train} images, the official training set) and validation (\V{n-val} images drawn from the official test set, stratified by class); CIFAR-10.1 v6 for testing (\V{n-test} images) \\
		Channel uses & \V{k-sym} complex symbols per image (bandwidth compression ratio 5/12) \\
		Optimizer & Adam, $\beta_1=\V{adam-b1}$, $\beta_2=\V{adam-b2}$ \\
		Learning rate & \V{lr0}, with per-epoch cosine annealing to \V{lr-min} \\
		Epochs, batch size & \V{epochs} epochs (\V{steps-per-epoch} steps per epoch), batch size \V{batch} \\
		Training SNR & $\mathcal{U}(\V{snr-train-lo},\V{snr-train-hi})$~dB, drawn independently per image \\
		Data augmentation & Random horizontal flip (probability \V{flip-p}) \\
		Loss function & Mean squared error (MSE) \\
		Gradient clipping & Gradient-norm threshold \V{clip} for all methods; fraction of batches clipped in the last 50 epochs: \V{clip-rot-low3-min}--\V{clip-rot-low3-max} for the rotation trick with BPSK, QPSK, and 16QAM, and at most about \V{clip-gb-m2-max} otherwise (Section~\ref{app:baselines} of the Supplementary Material) \\
		Model selection & Epoch with the lowest validation MSE \\
		Test SNR & \V{snr-test-lo} to \V{snr-test-hi}~dB in steps of 1~dB (\V{n-snr-test} points) \\
		Random seeds & \V{seeds}; for a given seed, all methods share the network initialization and the order of the training data \\
		$\sigma_v^2$ of DJSCC-DiVeQ & BPSK \V{sv2-m2}, QPSK \V{sv2-m4}, 16QAM \V{sv2-m16}, 64QAM \V{sv2-m64} (selection: Section~\ref{app:sigma} of the Supplementary Material) \\
		DeepJSCC-Q & $\lambda=\V{q-lambda}$; $\sigma_q$ starts at \V{q-sigma-start} and increases by \V{q-sigma-step} every \V{q-sigma-period} steps up to \V{q-sigma-max}; \V{q-sigma-eval} at inference \\
		Hardware & \V{hw-gpu} (\V{hw-gpu-mem}~GB), \V{hw-cpu} \\
		\bottomrule
	\end{tabular}
\end{table}

%% file: generated/tab_main.tex
\providecommand{\Numword}[1]{\ifcase\numexpr#1\relax Zero\or One\or Two\or Three\or Four\or Five\or Six\or Seven\or Eight\or Nine\else#1\fi}   %
\begin{table*}[!t]
	\caption{13-Point Average PSNR (\textnormal{dB}; Mean $\pm$ Standard Deviation) and SSIM of Each Method\\ Over the AWGN Channel (\V{n-test} Test Images; \Numword{\V{n-seeds}} Random Seeds)}
	\label{tab:main}
	\centering
	\footnotesize
	\renewcommand{\arraystretch}{1.15}
	\setlength{\tabcolsep}{5pt}
	\begin{tabular}{@{}lcccccccc@{}}
		\toprule
		& \multicolumn{2}{c}{BPSK} & \multicolumn{2}{c}{QPSK} & \multicolumn{2}{c}{16QAM} & \multicolumn{2}{c}{64QAM} \\
		\cmidrule(lr){2-3}\cmidrule(lr){4-5}\cmidrule(lr){6-7}\cmidrule(lr){8-9}
		Method & PSNR & SSIM & PSNR & SSIM & PSNR & SSIM & PSNR & SSIM \\
		\midrule
		Unquantized upper bound & \multicolumn{8}{c}{PSNR \V{psnr-an}$\pm$\V{psnrsd-an}, SSIM \V{ssim-an} (independent of the modulation)} \\
		DJSCC-DiVeQ (proposed) & \textbf{\V{psnr-dv-m2}}$\pm$\V{psnrsd-dv-m2} & \textbf{\V{ssim-dv-m2}} & \textbf{\V{psnr-dv-m4}}$\pm$\V{psnrsd-dv-m4} & \textbf{\V{ssim-dv-m4}} & \textbf{\V{psnr-dv-m16}}$\pm$\V{psnrsd-dv-m16} & \textbf{\V{ssim-dv-m16}} & \textbf{\V{psnr-dv-m64}}$\pm$\V{psnrsd-dv-m64} & \textbf{\V{ssim-dv-m64}} \\
		DeepJSCC-Q & \V{psnr-q-m2}$\pm$\V{psnrsd-q-m2} & \V{ssim-q-m2} & \V{psnr-q-m4}$\pm$\V{psnrsd-q-m4} & \V{ssim-q-m4} & \V{psnr-q-m16}$\pm$\V{psnrsd-q-m16} & \V{ssim-q-m16} & \V{psnr-q-m64}$\pm$\V{psnrsd-q-m64} & \V{ssim-q-m64} \\
		STE & \V{psnr-ste-m2}$\pm$\V{psnrsd-ste-m2} & \V{ssim-ste-m2} & \V{psnr-ste-m4}$\pm$\V{psnrsd-ste-m4} & \V{ssim-ste-m4} & \V{psnr-ste-m16}$\pm$\V{psnrsd-ste-m16} & \V{ssim-ste-m16} & \V{psnr-ste-m64}$\pm$\V{psnrsd-ste-m64} & \V{ssim-ste-m64} \\
		Gumbel-Softmax & \V{psnr-gb-m2}$\pm$\V{psnrsd-gb-m2} & \V{ssim-gb-m2} & \V{psnr-gb-m4}$\pm$\V{psnrsd-gb-m4} & \V{ssim-gb-m4} & \V{psnr-gb-m16}$\pm$\V{psnrsd-gb-m16} & \V{ssim-gb-m16} & \V{psnr-gb-m64}$\pm$\V{psnrsd-gb-m64} & \V{ssim-gb-m64} \\
		rotation trick & \V{psnr-rot-m2}$\pm$\V{psnrsd-rot-m2} & \V{ssim-rot-m2} & \V{psnr-rot-m4}$\pm$\V{psnrsd-rot-m4} & \V{ssim-rot-m4} & \V{psnr-rot-m16}$\pm$\V{psnrsd-rot-m16} & \V{ssim-rot-m16} & \V{psnr-rot-m64}$\pm$\V{psnrsd-rot-m64} & \V{ssim-rot-m64} \\
		\bottomrule
	\end{tabular}

	\vspace{3pt}
	\parbox{\textwidth}{\footnotesize Note: For each modulation, the highest PSNR and the highest SSIM among the quantization methods are in bold. Only the mean SSIM is listed; its standard deviation is at most \V{ssimsd-allq-max} in every group.}
\end{table*}

%% file: generated/tab_diff.tex
\begin{table*}[!t]
	\caption{Difference in 13-Point Average PSNR, DJSCC-DiVeQ Minus Each Method, With 95\textnormal{\%} Confidence Interval (\textnormal{dB}; Seed-Paired; Last Row: Unquantized Upper Bound Minus DJSCC-DiVeQ)}
	\label{tab:diff}
	\centering
	\footnotesize
	\renewcommand{\arraystretch}{1.15}
	\setlength{\tabcolsep}{8pt}
	\begin{tabular}{@{}lcccc@{}}
		\toprule
		Method & BPSK & QPSK & 16QAM & 64QAM \\
		\midrule
		DeepJSCC-Q & \V{dpsnr-m2} [\V{dpsnr-m2-lo}, \V{dpsnr-m2-hi}] & \V{dpsnr-m4} [\V{dpsnr-m4-lo}, \V{dpsnr-m4-hi}] & \V{dpsnr-m16} [\V{dpsnr-m16-lo}, \V{dpsnr-m16-hi}] & \V{dpsnr-m64} [\V{dpsnr-m64-lo}, \V{dpsnr-m64-hi}] \\
		STE & \V{dq-ste-m2} [\V{dq-ste-m2-lo}, \V{dq-ste-m2-hi}] & \V{dq-ste-m4} [\V{dq-ste-m4-lo}, \V{dq-ste-m4-hi}] & \V{dq-ste-m16} [\V{dq-ste-m16-lo}, \V{dq-ste-m16-hi}] & \V{dq-ste-m64} [\V{dq-ste-m64-lo}, \V{dq-ste-m64-hi}] \\
		Gumbel-Softmax & \V{dq-gb-m2} [\V{dq-gb-m2-lo}, \V{dq-gb-m2-hi}] & \V{dq-gb-m4} [\V{dq-gb-m4-lo}, \V{dq-gb-m4-hi}] & \V{dq-gb-m16} [\V{dq-gb-m16-lo}, \V{dq-gb-m16-hi}] & \V{dq-gb-m64} [\V{dq-gb-m64-lo}, \V{dq-gb-m64-hi}] \\
		rotation trick & \V{dq-rot-m2} [\V{dq-rot-m2-lo}, \V{dq-rot-m2-hi}] & \V{dq-rot-m4} [\V{dq-rot-m4-lo}, \V{dq-rot-m4-hi}] & \V{dq-rot-m16} [\V{dq-rot-m16-lo}, \V{dq-rot-m16-hi}] & \V{dq-rot-m64} [\V{dq-rot-m64-lo}, \V{dq-rot-m64-hi}] \\
		\midrule
		Unquantized upper bound & \V{qloss-m2} [\V{qloss-m2-lo}, \V{qloss-m2-hi}] & \V{qloss-m4} [\V{qloss-m4-lo}, \V{qloss-m4-hi}] & \V{qloss-m16} [\V{qloss-m16-lo}, \V{qloss-m16-hi}] & \V{qloss-m64} [\V{qloss-m64-lo}, \V{qloss-m64-hi}] \\
		\bottomrule
	\end{tabular}
\end{table*}

%% file: generated/tab_papr.tex
\providecommand{\Numword}[1]{\ifcase\numexpr#1\relax Zero\or One\or Two\or Three\or Four\or Five\or Six\or Seven\or Eight\or Nine\else#1\fi}   %
\begin{table}[!t]
	\caption{PAPR of the Transmitted Symbols of Each Method\\ With 16QAM and 64QAM (\textnormal{dB}; \V{n-test} Test Images,\\ \Numword{\V{n-seeds}} Random Seeds, Averaged Over \V{n-snr-test} SNRs)}
	\label{tab:papr}
	\centering
	\footnotesize
	\renewcommand{\arraystretch}{1.15}
	\setlength{\tabcolsep}{3.5pt}
	\begin{tabular}{@{}lcccc@{}}
		\toprule
		& \multicolumn{2}{c}{16QAM} & \multicolumn{2}{c}{64QAM} \\
		\cmidrule(lr){2-3}\cmidrule(lr){4-5}
		Method & Mean & 99th pct. & Mean & 99th pct. \\
		\midrule
		Unquantized upper bound & \multicolumn{4}{c}{Mean \V{papr-an}, 99th pct.\ \V{papr99-an}} \\
		DJSCC-DiVeQ (proposed) & \V{papr-dv-m16} & \V{papr99-dv-m16} & \V{papr-dv-m64} & \V{papr99-dv-m64} \\
		DeepJSCC-Q & \V{papr-q-m16} & \V{papr99-q-m16} & \V{papr-q-m64} & \V{papr99-q-m64} \\
		STE & \V{papr-ste-m16} & \V{papr99-ste-m16} & \V{papr-ste-m64} & \V{papr99-ste-m64} \\
		Gumbel-Softmax & \V{papr-gb-m16} & \V{papr99-gb-m16} & \V{papr-gb-m64} & \V{papr99-gb-m64} \\
		rotation trick & \V{papr-rot-m16} & \V{papr99-rot-m16} & \V{papr-rot-m64} & \V{papr99-rot-m64} \\
		Uniform usage & \V{papr-unif-m16} & --- & \V{papr-unif-m64} & --- \\
		\bottomrule
	\end{tabular}

	\vspace{3pt}
	\parbox{\columnwidth}{\footnotesize Note: The PAPR of an image is the ratio of the peak power to the average power of its transmitted complex symbols; the mean and the 99th percentile (99th pct.) are taken over all test images. The unquantized upper bound does not depend on the modulation.}
\end{table}